\documentclass[]{pasj02}
\usepackage[switch,mathlines]{lineno}

\usepackage{natbib}
\usepackage{amsmath}
\usepackage{graphicx}
\usepackage{longtable}
\usepackage{array}
\usepackage{enumitem}
\usepackage{url}
\graphicspath{{figures/}}\makeatletter\let\orig@makecaption\@makecaption\renewcommand{\@makecaption}[2]{\leftskip\z@\rightskip\z@\parfillskip\z@\@plus1fil\relax\orig@makecaption{#1}{#2}}\makeatother

\providecommand{\href}[2]{#2}

\providecommand{\aap}{A\&A}
\providecommand{\aaps}{A\&AS}
\providecommand{\aj}{AJ}
\providecommand{\apj}{ApJ}
\providecommand{\apjs}{ApJS}
\providecommand{\araa}{ARA\&A}
\providecommand{\mnras}{MNRAS}

\providecommand{\nat}{Nature}
\providecommand{\pasj}{PASJ}
\providecommand{\pasp}{PASP}

\jyear{2026}
\Received{}
\Accepted{}

\begin{document}

\title{Spatially Resolved Crowding Bias, Completeness, and Photometric Uncertainty Maps from 2MASS Atlas Images of the
Galactic Bulge}

\author{
  Siyang \textsc{Li},\altaffilmark{1}\altemailmark\orcid{0000-0002-8623-1082}
  \email{seanli@berkeley.edu}
Arief \textsc{Ahmad},\altaffilmark{2,3}
  Noriyuki \textsc{Matsunaga},\altaffilmark{2}
  Alexei V. \textsc{Filippenko},\altaffilmark{1}  
  Shogo \textsc{Nishiyama},\altaffilmark{4}
  Yoshifusa \textsc{Ita},\altaffilmark{5}
  Gracelynn \textsc{Jost},\altaffilmark{1}
  Yash \textsc{Mehta},\altaffilmark{1}
  Elaina \textsc{Sadler},\altaffilmark{1}
  and Julian \textsc{Shapiro}\altaffilmark{1}
}

\altaffiltext{1}{Department of Astronomy, University of California, Berkeley, CA 94720-3411, USA}
\altaffiltext{2}{Department of Astronomy, School of Science, The University of Tokyo, 7-3-1 Hongo, Bunkyo-ku, Tokyo 113-0033, Japan}
\altaffiltext{3}{National Astronomical Observatory of Japan, 2-21-1 Osawa, Mitaka, Tokyo 181-8588, Japan}
\altaffiltext{4}{Faculty of Education, Miyagi University of Education, Aoba-ku, Sendai, Miyagi 980-0845, Japan}
\altaffiltext{5}{Astronomical Institute, Tohoku University, Sendai, Japan}


\maketitle

\begin{abstract}
Toward the Galactic bulge, light from unresolved or resolved neighbors makes stars appear brighter than they are, and some stars are not detected at all because they are blended with brighter neighbors. We measure both these crowding biases and incompleteness effects for point-spread-function (PSF) photometry of the 2MASS Atlas Images covering $-4.36^\circ < l < +3.99^\circ$ and $-3.35^\circ < b < +2.62^\circ$: 1,735 images in each of $J$, $H$, and $K_s$, over 54.33~deg$^2$. We inject synthetic stars of known magnitude and measure them with our Source Extractor and PSFEx pipeline. We map the median bias, measured minus injected magnitude, in 100 cells per image and 0.2~mag bins. The median bias then reaches $-0.10$~mag at $J = 14.0$, $H = 13.0$, and $K_s = 12.4$~mag. The median completeness falls below 50\% at $J = 14.4$, $H = 13.2$, and $K_s = 12.6$~mag. In $J$ and $H$, the bias is concentrated in two lobes south and north of the Galactic plane; in $K_s$, the inner plane is as biased as the lobes. At the $-0.10$~mag level, a single correction for all cells would be wrong by 0.2~mag or more in 10--15\% of the cells. A per-cell correction, tested on held-out synthetic stars, reduces the median magnitude residual to within 0.04~mag down to $J = 14.4$ (except at 13.2), $H = 12.8$, and $K_s = 12.2$~mag.
\end{abstract}

\section{Introduction}\label{sec:intro}

The structure, age, and chemistry of the Galactic bulge record how the inner Milky Way formed \citep{Barbuy2018}. Because the bulge lies behind heavy dust extinction near the Galactic plane, its central, low-latitude region is most commonly studied in the near-infrared \citep[NIR; e.g.,][]{Nagayama2003, Skrutskie2006, Minniti2010, Sumi2025}. The Two Micron All Sky Survey  \citep[2MASS;][]{Skrutskie2006} imaged the whole sky in the $J$, $H$, and $K_s$ bands between 1997 June and 2001 February using two 1.3\,m telescopes at Mt.~Hopkins and Cerro Tololo with a pixel scale of $2.0''$ \citep{Cutri2003}. 2MASS remains one of the standard 
NIR photometric references for the bulge.

The PRime-focus Infrared Microlensing Experiment \citep[PRIME;][]{Sumi2025} is a time-series microlensing survey of the Galactic bulge. It uses an NIR
imager on a dedicated 1.8\,m telescope at the South African Astronomical Observatory, Sutherland. The imager has $Z$, $Y$, $J$, and $H$ filters, and a narrow-band filter whose three passbands (1.063, 1.243, and 1.630\,$\mu$m) are each selected by pairing it with the $Y$, $J$, or $H$ filter. Its pixel scale is $0.5''$, and its field of view is $1.21^\circ \times 1.21^\circ$ (1.45\,deg$^2$) including detector gaps. The primary observing area consists of 35 Galactic-bulge fields, which are centered between $l = -3.75$ and $+3.39^\circ$ and between $b = -2.75$ and $+2.01^\circ$. These 35 fields define the sky area of this paper (Section~\ref{sec:footprint}).

Besides its microlensing targets, PRIME's repeated 
NIR photometry records ``over a thousand variable stars, including Mira variables, which are useful for studying the Galactic structure'' \citep{Sumi2025}. Miras are pulsating asymptotic giant branch (AGB) stars. Their 
NIR period--luminosity relation (PLR) converts a period, measured from a light curve, into an absolute magnitude \citep{Whitelock2008}. When such relations are available in two or more of $J$, $H$, and $K_s$, the mean apparent magnitudes over the pulsation cycle in those bands give both the distance and the extinction along the line of sight. Applied to Miras toward the Galactic center with periods of 100--350\,d, measured in $H$ and $K_s$, this method gives a distance of $8.24 \pm 0.08_{\rm stat} \pm 0.42_{\rm sys}$\,kpc \citep{Matsunaga2009}. 

Variable-star characterizations in the Galactic bulge often tie their photometric zero points to 2MASS, or another NIR survey such as VISTA Variables in the V\'ia L\'actea \citep[VVV;][]{Minniti2010}. However, such an approach inherits any bias in the survey magnitudes of calibration stars that are blended or crowded with neighbors \citep{Hajdu2020}. Averaging over many calibration stars reduces the effect of their random errors on the zero point, but it does not reduce a bias that depends on magnitude and is shared by the calibration stars.

In addition to extinction, photometry is also limited by crowding in the bulge. Crowding biases photometry because light from neighboring stars, which can be either resolved or unresolved, falls inside the aperture or the point-spread-function (PSF) fit. As a result, a star is measured brighter than it actually is. The size of this bias depends on the local stellar density and on the star's own brightness. Crowding also lowers the completeness, the fraction of stars that are detected. A star that sits near a brighter neighbor, or in the wings of one, may not be detected at all. Both effects can be measured with artificial-star tests. In these tests, synthetic stars of known magnitude are injected into the original images and then recovered with the same photometry.

Crowding biases of this kind have been measured before, but not for 2MASS toward the bulge with both spatial and magnitude resolutions. The method is long established: \citet{Butcher1977} inserted artificial-star images of known magnitude into digitized photographic plates of the Large Magellanic Cloud to measure the uncertainties and completeness of the photometry, \citet{Stetson1987} described how to add artificial stars to an image with DAOPHOT, and \citet{Stetson1988} used them to measure the accuracy and completeness of their photometry. In the ISOGAL survey of the inner Galaxy, artificial-star tests measured stars 
to be brighter than when they were injected 
\citep{Schuller2003}. VVV was designed to survey 520\,deg$^2$ of the bulge and an adjacent section of the mid-plane and observed in five 
NIR passbands with the VISTA telescope \citep{Minniti2010}. For VVV, \citet{Surot2019} reported the dispersion of the differences between the recovered and injected magnitudes of the artificial stars and did not report the median or the sign of those differences. In an NIR
bulge field, \citet{Zoccali2003} found that the distribution of input minus output magnitude is asymmetric; occasional blends gave a brighter output magnitude. The DECaPS2 survey mapped a depth over its Galactic-plane survey area, which includes the bulge. This depth is the magnitude at which the median bias of recovered injected sources reaches a fixed threshold \citep{Saydjari2023}; it is a single magnitude at each sky position in each band. 

Outside the Milky Way, artificial-star tests have been used to measure and correct crowding biases. For Cepheids used as standard candles to measure the Hubble constant, \citet{Riess2016},  \citet{Hoffman2016}, and  \citet{Riess2022}, for instance, added artificial stars near each Cepheid and used the difference between their injected and recovered magnitudes to correct the Cepheid photometry for crowding biases. \citet{Riess2025} applied the same correction to JWST images of Cepheids in NGC 3447 and its tidal companion, NGC 3447A. Across all 19 supernova hosts observed with JWST, they found that the evidence against crowding as the solution to the Hubble tension exceeds 8$\sigma$. Artificial-star tests also measure the 
uncertainties, bias, and completeness of photometry of the tip of the red giant branch (TRGB), another standard candle, \citep[e.g.,][]{Hatt2017, Jang2018, Freedman2019, Anand2022}, and crowding biases for the J-region asymptotic giant branch (JAGB) distance indicator as well \citep{Li2024, Li2025}. 

Other studies of resolved stellar populations use the same tests to measure completeness and photometric uncertainties, for example, the ACS Nearby Galaxy Survey Treasury \citep{Dalcanton2009}, the Panchromatic Hubble Andromeda Treasury in M31 (PHAT; \citealt{Dalcanton2012, Williams2014}) and its Triangulum Extended Region in M33 (PHATTER; \citealt{Williams2021}), and the JWST Resolved Stellar Populations Early Release Science program \citep{Weisz2024}. For 2MASS, the survey's analysis of its performance in the Galactic plane published no map of a crowding-induced magnitude bias \citep{Carpenter2003}. \citet{Wilson2017} estimated that one in three 2MASS stars in the Galactic plane at $J = 13.4$~mag is contaminated by unresolved stars up to 5 mag fainter. \citet{Foster2012} estimated the completeness of 2MASS and UKIDSS images toward dark clouds by injecting synthetic stars and recovering them with Source Extractor, using their own detection and photometry rather than the procedures that produced the 2MASS catalog. \citet{Portail2017} estimated the incompleteness of the 2MASS catalog by comparison with the deeper VVV photometry, completeness-corrected by \citet{Wegg2013}, and included it in the selection function of the ARGOS spectroscopic survey; in three ARGOS fields at $b = -5^\circ$, 2MASS is only about 45\% complete at $K_s \approx 14$~mag. We are not aware of a spatially resolved map, as a function of magnitude, for the crowding-induced bias of 2MASS-image photometry toward the bulge.

In this paper, we measure the crowding-induced magnitude bias of PSF photometry on the 2MASS Atlas Images by adapting the grid-based artificial-star test approach from \cite{Li2024, Li2025}, which was used to correct JAGB photometry 
to determine 
distances to extragalactic Type Ia supernova hosts and measure the Hubble constant, in the context of the Hubble tension. The advantage of this approach is that by computing local crowding biases of spatially placed grid cells, the computational expense of such tests is lowered enough to make feasible characterization of stellar populations spanning a large sky area with magnitude resolution. We make this measurement over the whole PRIME primary-field footprint, in $J$, $H$, and $K_s$, mostly motivated as a pathfinder to correct future PRIME and Galactic bulge photometry \citep[e.g., Japan Astrometry Satellite Mission for INfrared Exploration (JASMINE) Telescope;][]{Kawata2024} for such biases, but the applications of these maps can extend to other fields as well. The result is a map of the median bias, together with a map of the completeness.

Our photometry uses Source Extractor (SExtractor; \citealt{Bertin1996}), with a PSF model built by PSFEx \citep{Bertin2011}. The synthetic stars pass only through this software, so the maps describe our pipeline on these images. We pesent the data in Section~\ref{sec:data}, the method in Section~\ref{sec:method}, and the results in Section~\ref{sec:results}. Section~\ref{sec:use} discusses how the maps can be used. Section~\ref{sec:discussion} compares the maps with earlier work and discusses their implications for the PRIME fields. Sections~\ref{sec:release} and \ref{sec:summary} describe the data release and summarize the paper.

\section{Data}\label{sec:data}

\subsection{Footprint}\label{sec:footprint}
The sky area analyzed here is set by the 35 primary Galactic-bulge (GB) fields of the PRIME survey \citep{Sumi2025}. Each of these PRIME fields is a square $1.21^\circ$ on a side. The squares are centered on the field centers in Table~4 of \citet{Sumi2025}. The centers form five rows of seven, spaced $1.19^\circ$ apart in both $l$ and $b$. Adjacent squares therefore overlap by $0.02^\circ$.

\begin{figure}
\centering
\includegraphics[width=\columnwidth]{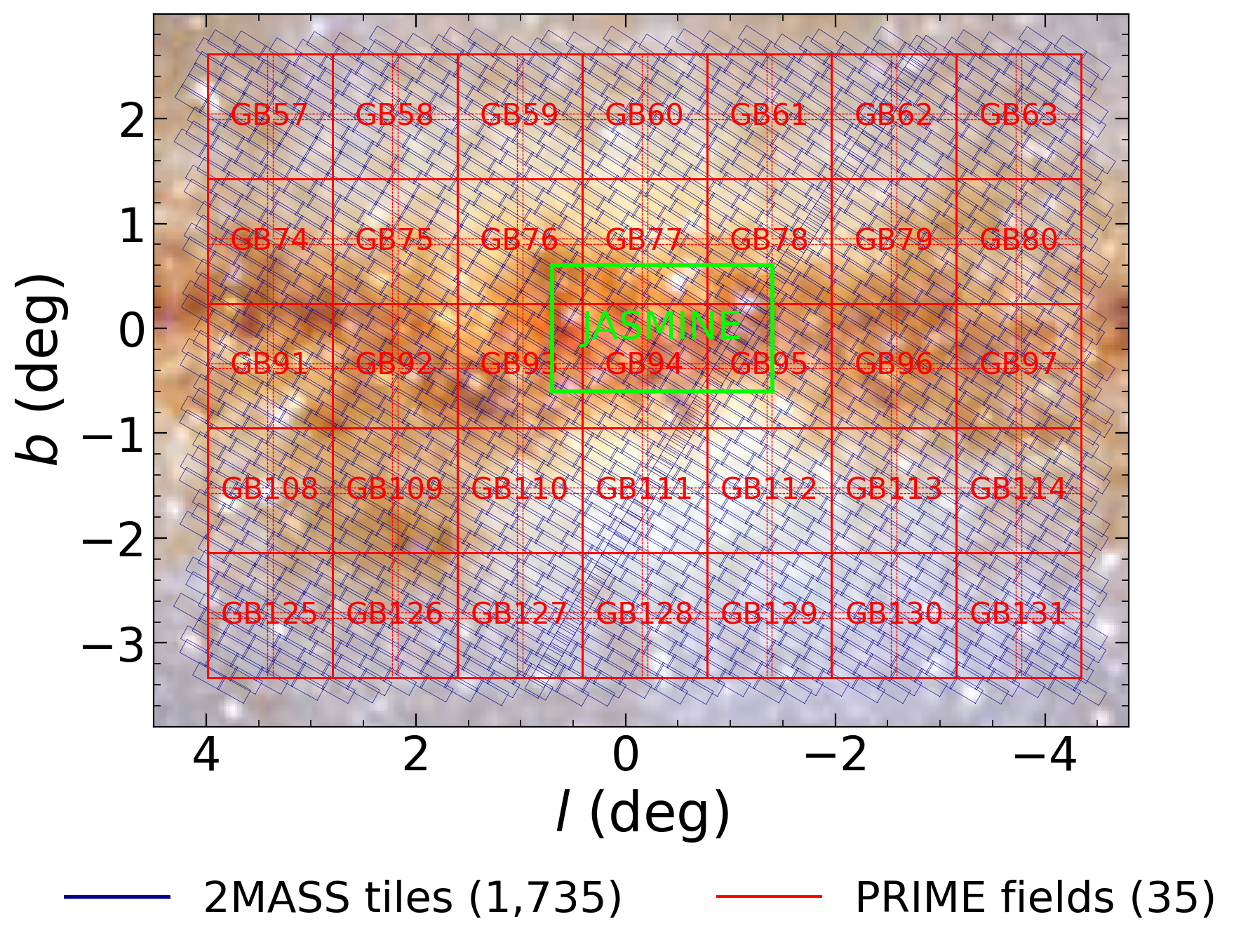}
\caption{The 35 primary PRIME Galactic-bulge fields (red squares, labeled by field name; dashed red lines mark the detector chips), the 1,735 2MASS Atlas $J$ images analyzed here (blue outlines), and the planned survey area of the JASMINE Galactic Center Survey, $-1.4^\circ < l < 0.7^\circ$ and $-0.6^\circ < b < 0.6^\circ$ (green; \citealt{Kawata2024}). The background is the 2MASS all-sky image \citep{Skrutskie2006}, displayed with the \texttt{mw\_plot} Python package.\label{fig:footprint}}
\end{figure}

The 1,735 images used in this study are the 2MASS Atlas Images that overlap the union of the 35 squares (Figure~\ref{fig:footprint}), together with one image whose edge lies 1.07$''$ outside the square of GB125. Together these images cover 54.33\,deg$^{2}$. We call this area the ``footprint.'' We exclude the nine low-extinction PRIME fields (GB124, GB141--GB148; \citealt{Sumi2025}, Table~4).

\subsection{The images}\label{sec:images}
We measure the bias on 2MASS Atlas Images, the survey's coadded images. The Atlas Images are built from the survey's $8.5' \times 6^\circ$ scans \citep{Cutri2003} and resampled to $1''$ pixels \citep{Skrutskie2006}. The individual 1.3\,s exposures of a scan will be referred to as ``frames.'' Each Atlas Image pixel is an average of about six pixels from these frames \citep{Cutri2003}. In this footprint, 1,672 images are $512 \times 1024$~px and 63 are $512 \times$ 819--825~px. Over the 1,735 images of each band, the stellar full width at half-maximum intensity (FWHM) is 3.2--4.1 pixels. The median FWHM is 3.6, 3.5, and 3.6 pixels in $J$, $H$, and $K_s$, respectively.

Each of the 1,735 Atlas Image positions on the sky has a $J$, an $H$, and a $K_s$ image, which we downloaded from the IRSA image server.\footnote{\url{https://irsa.ipac.caltech.edu/ibe/data/twomass/allsky/allsky/}} All 1,735 were observed with the southern 2MASS telescope at Cerro Tololo between 1998 and 2000. The 2MASS All-Sky Survey Scan Information Table gives, for each scan, the magnitude at which a star has a signal-to-noise ratio (SNR) of 10. Across the images, this 
spans $J = 16.03$--16.51~mag (median 16.36~mag), $H = 15.11$--15.71~mag (median 15.39~mag), and $K_s = 14.58$--14.98~mag (median 14.82~mag).

\subsection{The Point Source Catalog}\label{sec:psc}
We use the 2MASS Point Source Catalog \citep[PSC;][]{Cutri2003PSC} for two purposes: to set the magnitude bounds for the artificial-star tests, and to test our photometric pipeline against it (Section~\ref{sec:pscmethod}). The catalog records how each magnitude was measured in its read flag (rd\_flg in the catalog). Magnitudes with read flag 2 come from profile-fit photometry on the 1.3\,s exposures. Some stars saturate those exposures and are instead measured with aperture photometry on the shorter 51\,ms reads; these carry read flag 1.

\section{Methods}\label{sec:method}

\subsection{Overview}\label{sec:overview}
Artificial-star tests can be used to estimate biases that arise from the photometric measurement process. Such a test adds synthetic stars of known magnitude to an image and measures them with a particular pipeline. The difference between the injected and recovered magnitudes gives the bias, and the fraction of injected stars that are recovered gives the completeness. These biases and completeness fractions are specific to that pipeline and apply only to the photometric catalogs made with the same pipeline used for the artificial-star tests.

Artificial-star tests are computationally expensive. For Cepheids, for example, synthetic stars are added and measured around each Cepheid in turn, and these per-star tests take days or weeks to run. Tests of this kind are not feasible for every star in a large population spread across a wide area of sky. To make artificial-star tests practical for populations of JAGB stars, \citet{Li2024} and \citet{Li2025} developed a grid-based approach. They divided each image into a $10 \times 10$ grid of cells and placed 200 artificial stars in each cell at each of three magnitudes spaced 1~mag apart \citep{Li2024} to estimate the local crowding bias in each cell, interpolated across magnitudes. Our artificial-star-test pipeline is adapted from this approach.

We describe the bias in a synthetic star's measured magnitude by its offset $\Delta m$, defined throughout as
\begin{equation}
\Delta m = m_{\rm measured} - m_{\rm injected}\, .
\end{equation}
\noindent A star measured too bright has a smaller measured magnitude, so it has $\Delta m < 0$. We map two quantities: the median of $\Delta m$ over the recovered synthetic stars, and the completeness, the fraction of the injected artificial stars that are recovered. We map both over a grid of 100 cells per image (defined below) and in each 0.2 mag bin of injected magnitude, in $J$, $H$, and $K_s$, over the 1,735 Atlas Images of Section~\ref{sec:data}.

Several terms recur throughout the paper. A cell is one of the 100 equal rectangles into which we divide each image (Section~\ref{sec:injection}). A magnitude bin is one 0.2\,mag interval of injected magnitude, named by its center. The bias of a cell at a magnitude bin is the median of $\Delta m$ over the synthetic stars recovered in that cell and magnitude bin. Part of this bias is not caused by crowding, because the pipeline produces some bias even for a star with no neighbors. We measure that part for each image on a blank frame, an artificial image with no real stars, and call it the ``blank-frame bias'' $\Delta m_{\rm model}$ (Section~\ref{sec:dmodel}). The mapped crowding bias is thus the total bias minus the image's $\Delta m_{\rm model}$ at a bright reference magnitude bin. The footprint median at a magnitude bin is the median of the mapped bias over all cells of all images in the footprint that have a measurement at that single bin magnitude. Not every image has every magnitude bin, because a faint magnitude bin is dropped from an image when it lies below that image's detection limit, measured on the blank frame (Section~\ref{sec:dmodel}).

\subsection{The photometry pipeline}\label{sec:pipeline}
Every magnitude in this paper, of synthetic stars and of real stars, comes from one photometry pipeline. We perform all source detection and photometry with SExtractor \citep{Bertin1996} and its companion program PSFEx \citep{Bertin2011}, which we run through the STDPipe Python package \citep{Karpov2021}. SExtractor first subtracts a background map, which it estimates on a grid of boxes called the ``mesh.'' It then smooths (convolves) the image with a filter, detects a source wherever a group of connected pixels lies above a threshold, and measures each source. PSFEx builds a model of the PSF, tabulated on a pixel grid, from the detections in a SExtractor catalog that it selects as likely point sources. SExtractor can then fit that model to each source to obtain a PSF magnitude.

The pipeline also needs the gain of each image, the number of detected electrons per data number. The gain sets the Poisson noise added to each synthetic star, and it enters SExtractor's noise model.\label{sec:gain} Because each Atlas Image pixel is an average of several frames, the gain of an Atlas Image is the frame gain times the number of frames averaged per pixel, which is 6. The frame gain depends on the period in which the image was observed. Table~\ref{tab:gain} lists the frame gains of the southern telescope in each period, taken from the gain column of the coadd noise parameters table in the 2MASS Explanatory Supplement \citep{Cutri2003}. For each of our images, all of which come from the southern telescope (Section~\ref{sec:images}), we take the frame gain from the column of Table~\ref{tab:gain} that matches its observation date and multiply it by 6.

\begin{table}
\caption{Frame gains of the southern 2MASS telescope, in detected electrons per data
number \citep{Cutri2003}\label{tab:gain}}
\begin{center}
\footnotesize
\begin{tabular}{lcc}
\hline\hline
Band & 1998-03-01 to 1999-02-26 & 1999-02-27 onward \\
\hline
$J$ & 8.5 & 6.8 \\
$H$ & 8.0 & 6.3 \\
$K_s$ & 9.9 & 10.0 \\
\hline
\end{tabular}
\end{center}
\par\noindent{\footnotesize }
\end{table}

Every image is processed independently in the following steps.
\begin{enumerate}
    \item Masking: SExtractor must be told about pixels that have no finite value or are saturated. We mask pixels with no finite value throughout. Pixels at or above the 16-bit ceiling of 65,535 data numbers are clipped to that value. We pass these pixels to SExtractor in its flag image, a map that marks pixels for SExtractor, so that a detection including one of them carries a flag. The pixels are not removed, so they are still used in detection and in the PSF fit.
    \item PSF model: We run PSFEx once per image, on the unmodified image, to build one PSF model for the whole frame, held constant across the image with no dependence on position. PSFEx itself chooses the stars that enter the model: from a SExtractor catalog of the image, it keeps the detections that it judges to be likely point sources. STDPipe's PSFEx wrapper runs SExtractor to make that catalog with the wrapper's default detection settings, which are a threshold of two times the local background noise per pixel (as SExtractor estimates that noise), at least 5 connected pixels, and no smoothing filter. We leave these defaults unchanged. The detection step (step 4 below) is a separate SExtractor run with its own settings, which differ from these in the smoothing and in the number of connected pixels. The wrapper also makes a preliminary SExtractor pass with the same detection settings to set the size of the normalization aperture, whose radius is twice the median FWHM of the unflagged detections in that pass. PSFEx cuts out a stamp, a small pixel image around each star, and normalizes the stamp by the star's flux in this aperture. These stamps, again the wrapper's default, are six times the aperture radius plus one pixel on a side, made odd so that each stamp has a central pixel; because the radius is twice the FWHM, a stamp extends about six FWHM on each side of the star and so includes its wings. All other PSFEx settings that affect the model are its defaults. Because the same model draws the synthetic stars and measures them, the test does not include any PSF mismatch between injection and measurement.
    \item Image FWHM: A typical star width for each image sets the radius used to match synthetic stars, and 2MASS PSC stars, to detections. One SExtractor pass over the unmodified image, with the settings of steps 4 to 6, gives the median FWHM of all detections. Half of this median FWHM is the matching radius for that image (Section~\ref{sec:recovery}).
    \item Detection: SExtractor finds the sources with a Gaussian smoothing kernel of 1 px standard deviation, truncated at two standard deviations, a threshold of two times the local background noise per pixel, and at least 3 connected pixels per detection. It estimates the background on a mesh of 16$\times$16 px boxes, with its default filtering of the mesh, and derives from that background map the per-pixel noise used for thresholding. We use this mesh instead of SExtractor's default of 64 px because we find that the bulge's sky background can vary on scales finer than 64 px.
    \item Measurement: SExtractor measures each detection with the image's gain, defined above, and the PSF model of step 2. It reports two magnitudes for each detection. The first is an aperture magnitude, the flux summed in a circle of radius 3 px, which we use for the 
    SNR and positive-flux cuts of step 6 and for choosing among several detections (Section~\ref{sec:recovery}). The second is a PSF-fit magnitude, the measured magnitude used throughout this paper. We convert it to the 2MASS system by adding the zero point recorded in the Atlas Image header, MAGZP. MAGZP is the survey's nightly calibrated photometric zero point for that image, from the same nightly calibration as the catalog (\citealt{Cutri2003}, Sections IV.3 and IV.8). Every star on an image gets the same zero point.
    \item Cuts and flags: We apply two cuts, discarding detections whose aperture magnitude error exceeds 0.2 mag 
    (SNR below about 5.4) and detections whose aperture flux is not positive. SExtractor also sets flags on a detection to warn of problems such as blending. We discard no detection for its flags and store the flags with every measurement. All other SExtractor parameters, including the deblending settings, are SExtractor's defaults, with two exceptions: MASK\_TYPE is set to NONE and WEIGHT\_TYPE to BACKGROUND. SExtractor's own saturation flagging is not used; saturation is instead handled by the clipping and flag image of the masking step.
    \item Restriction to the synthetic stars: When we measure synthetic stars, we need SExtractor's output only near their positions. SExtractor's ASSOC option accepts a list of positions and reports only the detections near them. We run SExtractor over the whole image with the synthetic stars added (Section~\ref{sec:injection}), with exactly the settings of steps 4 to 6, so real neighbors are detected and deblended (split from overlapping sources) as they would be in a normal run. With the ASSOC list set to the injected positions, SExtractor reports only the detections that lie within the matching radius of an injected position. More than one detection per injected position is possible, and Section~\ref{sec:recovery} gives the rule that picks one. The restriction does not change detection, background estimation, or photometry; it only limits the output. Without it, the PSF would be fit to every real star each time the image is measured with a new set of synthetic stars, and avoiding these fits significantly reduces the computational resources needed to run the tests across the Galactic bulge. We tested the restriction on a real image: every synthetic star recovered without the restriction comes back from the restricted run as the same detection, with identical position, magnitudex, and flags.
\end{enumerate}

\subsection{Comparison with the 2MASS Point Source Catalog}\label{sec:pscmethod}
Before the artificial-star tests, we run our pipeline on real stars, for two purposes: to check that the pipeline measures real stars sensibly, and to set the bright end of the injected range for the artificial-star tests. We run the same measurement (Section~\ref{sec:pipeline}) on each unmodified image, with the ASSOC list of positions set to the 2MASS Point Source Catalog (PSC) sources inside the frame. The PSF model is built the same way as in the artificial-star tests, and the settings, gain, zero point, and matching radius are also the same (Section~\ref{sec:injection}). We keep every catalog star in the frame, together with its catalog flags, SExtractor flags, and match distance, and apply quality cuts only afterward.

To compare our PSF magnitudes with the catalog magnitudes, we use only well-measured stars. We keep PSC stars that have photometric quality flag A. We also require contamination flag 0, meaning the star is unaffected by known artifacts or not detected in the band \citep{Cutri2003}, and SExtractor flags 0. For these stars we take the difference between the catalog magnitudes and our PSF magnitudes, catalog minus ours, and measure two of its properties: its median on each image, which we call the ``per-image offset,'' and any remaining trend with magnitude.

Saturation sets the bright end of the injected range. Stars that saturate the 1.3\,s exposures cannot be measured on the Atlas Images, because the Atlas Images are coadds of those exposures. The catalog measures such stars on the shorter reads instead and gives them read flag 1 rather than read flag 2 (Section~\ref{sec:data}). The magnitude at which the catalog switches from read flag 2 to read flag 1 therefore marks where the catalog stops using the 1.3\,s exposures, and this switching magnitude sets the bright end of the injected range. We find it from the catalog stars measured in this run, on each image that has at least ten stars of each read flag. On each such image, we fit the fraction of catalog stars that carry read flag 1 as a logistic function of magnitude,
\begin{equation}
P = \frac{1}{1 + \exp\left[(m - m_{50})/w\right]},
\end{equation}
where the knee $m_{50}$ is the magnitude at which half the stars carry read flag 1, and the width $w$ is the magnitude scale over which that fraction changes. The fit converges on 969 images in $J$, 1,714 in $H$, and 1,735 in $K_s$ (Figure~\ref{fig:saturation}, left). The $J$ count is lower because 766 $J$ images hold fewer than ten read-flag-1 stars. The median knee over images is $J = 9.162 \pm 0.006$~mag, $H = 8.804 \pm 0.005$~mag, and $K_s = 8.267 \pm 0.003$~mag, where the uncertainties are standard errors from a bootstrap over images. The 16th to 84th percentile ranges of the knee over images are 9.00--9.28~mag ($J$), 8.67--8.91~mag ($H$), and 8.16--8.36~mag ($K_s$), and the median widths are $0.059 \pm 0.004$, $0.073 \pm 0.001$, and $0.107 \pm 0.002$ mag. Rounding the median knees up to the 0.2\,mag grid of magnitude bins gives the bright ends of the injected artificial star test ranges: $J = 9.2$~mag, $H = 9.0$~mag, and $K_s = 8.4$~mag.

We also check that these bright ends are safe from saturation on the Atlas Images. We define the residual of a catalog star as its catalog magnitude minus our PSF magnitude, after removing its image's median offset. If bright stars saturated on the Atlas Images, the residual would bend away from a constant at the bright end, so the magnitude at which it bends tells us whether the injected bright ends are safe. We find that magnitude by fitting a two-piece least-squares model to the residual, flat on the faint side and a single straight line on the bright side, with the two pieces joined at a fitted break. The fit covers the range from 4.2 mag brighter to 2.8 mag fainter than each band's own read-flag knee. Section~\ref{sec:pscresult} gives the fitted breaks and compares them with the bright ends of the injected ranges.

\subsection{Injecting artificial stars}\label{sec:injection}
Crowding bias depends on the local stellar density, which can vary across an image, so we measure the bias separately in each cell of the image. We divide each image into a 10$\times$10 grid of 100 cells, with equally spaced boundaries in $x$ and $y$. On a 512$\times$1024 px image, a cell is 51.2$\times$102.4 px, or $0.85'\times1.71'$ since 1 px = $1''$. On the shorter images, the cells are correspondingly shorter in $y$. The 16 px background mesh of Section~\ref{sec:pipeline} is much smaller than these cells, so the background is resolved on scales finer than the map.

Atlas Images have dead columns at their left and right edges. We measured on a real image, with 2 px aperture photometry, that these columns affect the photometry out to a distance of 5 px, so we keep synthetic stars away from the image boundary. The margin is half the width of the PSF model's pixel stamp plus these 5 px. On a typical image, no synthetic star is placed within 13 px of the boundary; half the stamp width is 8 px for a 17$\times$17 px model, and PSFEx sets the stamp size per image. Because of this margin, the outermost cells are sampled over a slightly smaller area than their nominal size.

The injected magnitudes cover a fixed range in each band (Table~\ref{tab:ranges}). The bright end, where PSC sources switch from read flag 2 to read flag 1 (Section~\ref{sec:pscmethod}), is $J = 9.2$~mag, $H = 9.0$~mag, and $K_s = 8.4$~mag. The faint end is the magnitude at which the shallowest scan reaches a 
SNR of 10 (Section~\ref{sec:images}), 16.03, 15.11, and 14.58~mag, rounded down to the nearest 0.2 mag bin: $J = 16.0$~mag, $H = 15.0$~mag, and $K_s = 14.4$~mag. On a given image, the measured range can stop short of this faint end: a magnitude bin that lies below the image's own detection limit, measured on the blank frame, is dropped from that image (Section~\ref{sec:dmodel}). Low completeness does not drop a magnitude bin, and neither does the injection cap described below, which only stops further injection into a cell. Section~\ref{sec:maps} gives the magnitude bins that each image's products actually reach. We inject synthetic stars at the exact centers of the 0.2 mag bins spanning these ranges, so that the measured bias is the bias at the magnitude bin center.

We build each synthetic star from the image's own PSF model, evaluated at the chosen subpixel position and scaled with the header zero point to the flux that corresponds to the injected magnitude. To give the synthetic star the photon noise of a real star, we convert every positive-stamp pixel to electrons with the image's gain (Section~\ref{sec:pipeline}), replace that electron count with a Poisson draw, and add the stamp to the real image. The sky and its noise are therefore those of the real image. Pixels above the 16-bit ceiling after injection are clipped and flagged as in Section~\ref{sec:pipeline}. On every image, we check the magnitude-to-flux conversion by converting each magnitude bin's flux back to a magnitude through STDPipe's own routine. The rounding down to the 0.2 mag grid described above sets only the ends of the injected range; each synthetic star is injected at the exact center of its magnitude bin, so this round trip returns each bin's central magnitude to better than $10^{-9}$\,mag, a difference set only by floating-point arithmetic.

The number of synthetic stars injected into each (cell, magnitude bin) is not fixed in advance. Injection into a (cell, magnitude bin) continues until 100 of its stars have been recovered, so every cell and magnitude bin carries the same statistical weight, whatever its completeness. We record the number injected, which gives the completeness. In a cell whose completeness is near zero, this rule could run indefinitely, so to save computing time we cap the injections at 2,000 per (cell, magnitude bin), twenty times the target of 100 recoveries. A (cell, magnitude bin) that reaches the cap stops with however many recoveries it has, and it can be recognized in the products (Section~\ref{sec:products}) because its injected count equals the cap.

We inject the artificial stars into the images 20 at a time. One realization is one copy of the real image with these 20 synthetic stars added. Each realization is measured once and then discarded, so the next realization contains 20 different injected stars. The 20 stars go into 20 different cells, so two synthetic stars are never in the same cell. Blending between synthetic stars can then happen only for pairs in adjacent cells, but it is not excluded entirely. For an image with the median $J$ FWHM of 3.6 px, a simulation of this placement rule finds another synthetic star of the same realization within one FWHM of 0.007\% of the synthetic stars. Within a cell, we draw the position uniformly over the cell, clipped to the edge margin, and we draw the magnitude bin at random from the magnitude bins of that cell that have not yet reached the recovery target or the cap. The realizations run in parallel with independent random streams.

\subsection{Recovery, matching, and the bias statistic}\label{sec:recovery}
Before its offset $\Delta m$ can be recorded, each synthetic star has to be matched to a detection. A synthetic star is recovered if SExtractor reports a detection within half the image's median FWHM of the injected position that has a finite PSF magnitude and passes the aperture 
SNR cut of step 6 in Section~\ref{sec:pipeline}. The matching radius is half the FWHM, so that a detection centered on a neighboring real star more than half a FWHM away does not count as the synthetic star.

Sometimes several detections meet these conditions. The pipeline then keeps the one with the smallest aperture flux, which need not be the nearest. This tie-break comes from the implementation, which orders detections by decreasing aperture flux and keeps the last match. It can act only when two detections lie closer to each other than the matching diameter (twice the matching radius), which almost never happens. We checked this in the per-detection tables, which list every detection within the matching radius of each injected position (Section~\ref{sec:products}). These tables are available for 227 combinations of image and magnitude-range run, in $J$, $H$, and $K_s$, and contain 21,939,901 recovered synthetic stars. In them, only 3 pairs of detections in the same realization lie closer than the matching diameter, and keeping the nearest detection instead leaves every magnitude bin's cell medians unchanged to 0.0001 mag.

The detection kept may belong to a real neighbor rather than to the synthetic star. We make no attempt to tell the two apart, because such confusion is part of the bias being measured. For the same reason, we place no limit on how far the recovered magnitude may be from the injected one: discarding large differences would discard exactly the blends that produce the bias.

For every recovered star we record $\Delta m$. For each (cell, magnitude bin), the bias is the median of $\Delta m$ over its recovered stars, with no clipping, and the completeness is the number recovered divided by the number injected. The standard error of the median is $1.2533\times1.4826\times{\rm MAD}/\sqrt{N}$, where MAD is the median absolute deviation of $\Delta m$ over the cell's $N$ recovered stars. For a Gaussian distribution, half of the values lie within $0.6745\,\sigma$ of the median, so its MAD is $0.6745\,\sigma$; dividing the MAD by 0.6745, that is, multiplying it by $1.4826$, therefore gives the standard deviation $\sigma$, for which the standard error of the mean is $\sigma/\sqrt{N}$. The factor $1.2533=\sqrt{\pi/2}$ is how much larger the asymptotic standard error of the median is than that of the mean. We use the MAD instead of the sample standard deviation because the MAD is not inflated by the few stars that noise or a close neighbor pushes far from the median. We give this standard error in a separate array for every run ($\sigma_{\rm cell}$ in Table~\ref{tab:bias}). A (cell, magnitude bin) with no recovered star has no bias value.

We also store the SExtractor flags of each recovered star. The products carry a second version of the median of $\Delta m$ and of the recovered count under the zero-flag rule, which keeps only stars with no flag set. Most flagged stars are flagged because they were deblended. With both versions in the product, a user can read off the effect of including flagged stars. The maps and numbers in this paper use all recovered stars, because the flagged (chiefly deblended) detections are part of the confusion being measured. Section~\ref{sec:biasmag} gives the size of the difference.

\subsection{The blank-frame reference}\label{sec:dmodel}
An artificial-star test measures the total bias of the photometric measurement. Most of the difference between the injected and measured magnitudes of the artificial stars comes from crowding, but part of it can come from other sources. To isolate the crowding bias, we measure the other sources of bias that can be well characterized, and we subtract the first of the two described next. The first is the PSF fit itself, which can return a slightly different magnitude from the injected one even when the star is isolated, with negligible crowding, because of the nonzero extent of the PSF model, the subpixel sampling, and the noise. The second is a selection effect near the detection limit; there, the stars that happen to be detected are those that noise pushed brighter, so their median $\Delta m$ is negative even on a frame with no stars.

To separate these effects from crowding, we measure a reference curve $\Delta m_{\rm model}(m)$ for every image on a blank frame. The blank frame is an artificial image of the same size that contains no stars, with a constant sky equal to the median pixel value of the real image and Gaussian noise. The standard deviation of this noise is the difference between the real image's 50th and 16th percentile pixel values, which is a robust width of the pixel distribution. We inject synthetic stars into the blank frame 20 at a time, at uniformly random positions, at every magnitude bin of the injected range, and measure them with the identical pipeline, including the same PSF model, background mesh, gain, and matching radius.

In each magnitude bin, injection stops at whichever of two limits is reached first: 3,000 clean matches or 3,200 frames. A clean match is a star reported by the position-restricted measurement (step 7 of Section~\ref{sec:pipeline}) that lies within 1.5 px of its injected position with no SExtractor flag set. $\Delta m_{\rm model}(m)$ is then computed from the nearest detection that this measurement reports at each injected position, counting a detection if it lies within the matching radius and has a finite PSF magnitude. $\Delta m_{\rm model}(m)$ is the median $\Delta m$ of these detections over the injected positions. We store its uncertainty as 1.4826 times the median absolute deviation divided by the square root of the number of stars, the standard error of a mean for a Gaussian of that width. The asymptotic standard error of the median is 1.2533 times larger. That larger error is at most 0.0003 mag at the bright reference magnitude bin, whose $\Delta m_{\rm model}$ is subtracted in the maps (next paragraph). A magnitude bin with fewer than 10 blank-frame stars with a clean match lies below the frame's own detection limit. Such magnitude bins occur only at the faint end of the injected range, and we drop them from that image before the artificial-star test on the real image is run.

We measure $\Delta m_{\rm model}$ in the same run as the artificial-star test on the real image and store it with the products, without subtracting it from the stored bias. For the maps and tables of this paper, we subtract one constant per image from the bias at every magnitude: that image's $\Delta m_{\rm model}$ at a bright reference magnitude bin, $J = 9.2$~mag, $H = 9.0$~mag, and $K_s = 9.0$~mag. One constant is enough because $\Delta m_{\rm model}$ barely changes with magnitude over most of the range. From the brightest magnitude bin to $J = 13.4$~mag, $H = 12.4$~mag, and $K_s = 11.8$~mag, the median over images of $\Delta m_{\rm model}(m)$ minus its reference value stays within 0.0010, 0.0015, and 0.0012 mag of zero, and its 16th percentile is no lower than $-$0.0023 mag. There is also no step between the separately run magnitude ranges.

The constant also matters because the bias at the bright end differs from image to image. Before the subtraction, the median bias of each image at $H = 9.0$~mag scattered between images by 0.0045\,mag, and it tracked each image's blank-frame $\Delta m_{\rm model}$ with a Pearson coefficient of $r = +0.896$. Most of the image-to-image offset at the bright end is therefore the part that the blank frame predicts. At the reference magnitude bin the blank-frame completeness is close to 1, so the selection of noise-brightened stars near the detection limit, described above, does not enter the constant. At the faint end, by contrast, $\Delta m_{\rm model}$ is dominated by that selection and no longer represents the PSF-induced bias alone. We do not subtract the faint-end $\Delta m_{\rm model}$, because real stars measured by the same pipeline undergo the same selection.

\subsection{Products and maps}\label{sec:products}
The measurements are stored per image and then combined into maps of the sky. The products provided in this paper contain arrays over the 10$\times$10 cells and the magnitude bins: the median bias; the numbers of synthetic stars injected and recovered; the median bias and the recovered number under the zero-flag rule; the blank-frame curve described in Section \ref{sec:dmodel}, with its uncertainty and star count; the pixel boundaries of the cells; and the settings of the run (aperture, background mesh, gain, zero point, matching radius, recovery rule, the magnitude bins requested, and the magnitude bins actually measured).

We also keep per-image tables for every realization. They list every injected star and its measurement, and every detection that SExtractor reported within the matching radius of an injected position with a finite PSF magnitude and passing the aperture cuts. With these tables, a user can recompute the matching and the statistics with other choices, for any radius up to the matching radius.

To build the maps of Section~\ref{sec:results}, we project each cell onto the sky in Galactic longitude and latitude $(l, b)$, which all maps in this paper use. We convert the four corners of every cell to $(l, b)$ through the image's own world coordinate system and rasterize each cell onto a common grid of $0.004^\circ$ ($14.4''$) pixels. Where cells from overlapping images cover the same pixel, we average them. We also produce a separate coverage map, which gives the number of images contributing to each map pixel. Cells with no bias value are left empty.

\section{Results}\label{sec:results}

\subsection{Photometric catalog and comparison with the 2MASS Point Source Catalog}\label{sec:pscresult}
Our artificial-star tests measure the bias of our own pipeline, so the stars they are applied to should be those measured with that same pipeline. The run described in Section~\ref{sec:pscmethod} produces a catalog of such stars. That run measures the Point Source Catalog stars on each image with no synthetic stars added. On all 1,735 images per band, the run returned a measurement for 4,967,775 catalog stars in $J$, 5,056,284 in $H$, and 4,837,723 in $K_s$. These counts include only stars whose catalog magnitude is defined in that band. The catalog's read flag records how each catalog magnitude was measured. Read flag 2 means profile-fit photometry on the 1.3\,s exposures. Read flag 1 means aperture photometry on the shorter reads used for saturated stars. Of the measured stars, 4,442,194 ($J$), 4,688,258 ($H$), and 4,397,788 ($K_s$) carry read flag 1 or 2 in the band.

\begin{figure*}
\centering
\includegraphics[width=0.9\textwidth]{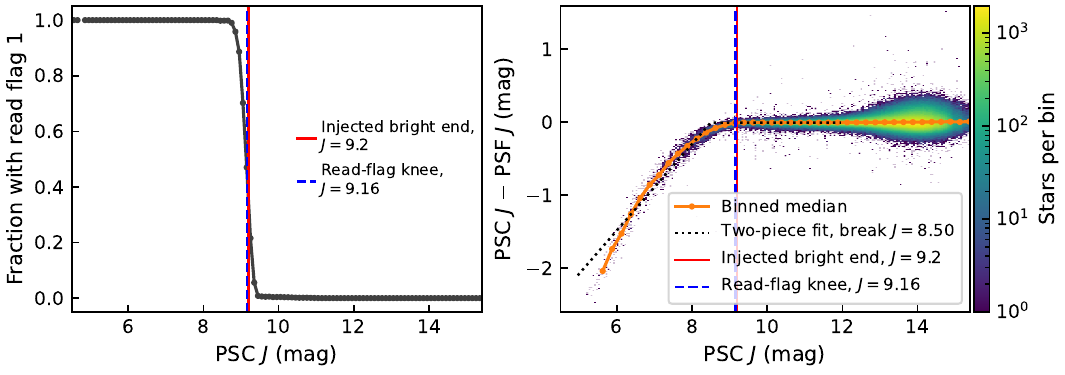}\\
\includegraphics[width=0.9\textwidth]{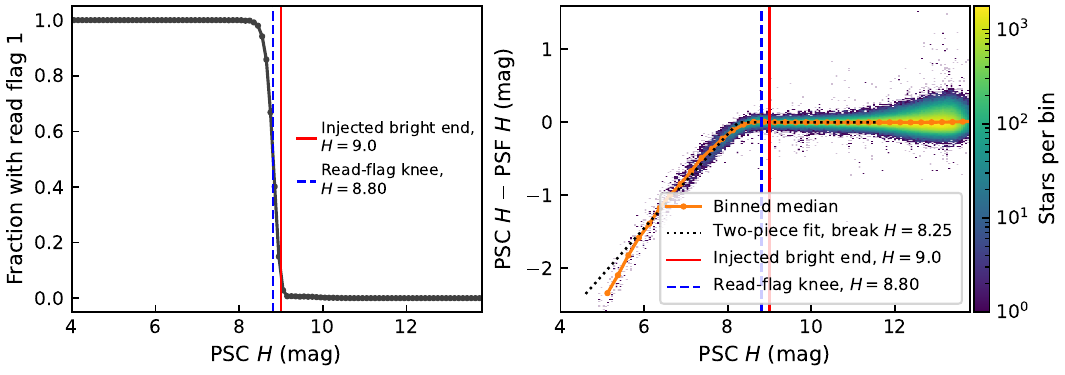}\\
\includegraphics[width=0.9\textwidth]{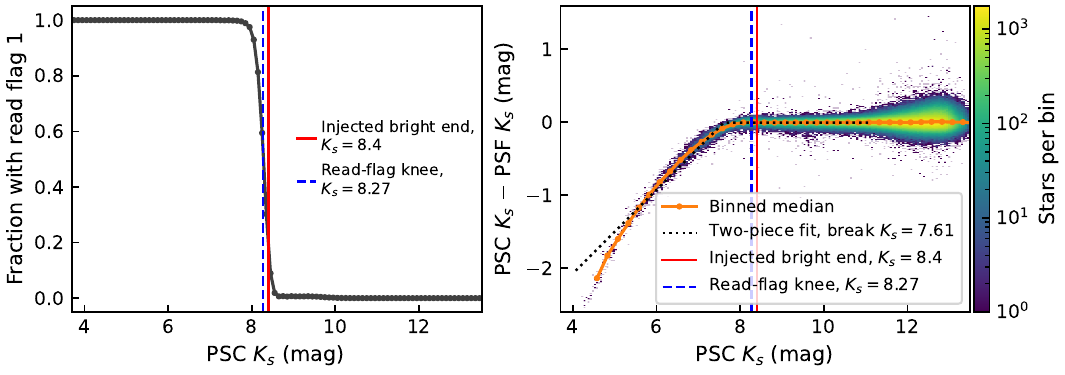}\par
\caption{Saturation threshold and the comparison with the 2MASS Point Source Catalog in $J$ (top), $H$ (middle), and $K_s$ (bottom). {\it Left:} fraction of matched catalog stars with read flag 1 in 0.1\,mag bins of catalog magnitude. {\it Right:} catalog minus our PSF magnitude after removing each image's median offset, for the stars that pass the quality cuts (Section~\ref{sec:pscresult}), with the median in 0.25\,mag bins holding at least 20 stars and the two-piece fit of Section~\ref{sec:pscresult}. The dashed line marks the median read-flag knee and the solid line indicates the bright end of the injected range.\label{fig:saturation}}
\end{figure*}

We compare our PSF magnitudes with the catalog magnitudes only for stars that pass the quality cuts of Section~\ref{sec:pscmethod}. These cuts keep catalog stars with photometric quality flag A, no contamination flag in the catalog, and no SExtractor flag in our measurement. These cuts leave 1,151,479 stars in $J$, 1,170,985 in $H$, and 1,177,159 in $K_s$. The median number of these stars per image is 739, 694, and 679. Of these stars, 99.6, 98.6, and 98.3\% carry read flag 2. We put our PSF magnitudes on the 2MASS PSC catalog's magnitude system with the zero point recorded in each image's header (MAGZP; Section~\ref{sec:pipeline}). To further refine this calibration, we compute the per-image offset. On each image, the per-image offset is the median of the catalog magnitude minus our PSF magnitude. A positive offset therefore means that our magnitudes are brighter than the catalog's. The median of the per-image offset over the 1,735 images is +0.025 mag in $J$, +0.009 in $H$, and +0.020 in $K_s$. The 16th to 84th percentile ranges over images are +0.008 to +0.041, $-$0.009 to +0.027, and +0.006 to +0.035. The robust standard deviation of the offset over images is 0.016, 0.018, and 0.015 mag. The most extreme images have offsets from $-$0.028 to +0.087 ($J$), $-$0.061 to +0.084 ($H$), and $-$0.060 to +0.086 ($K_s$). We apply this offset to our PSF magnitudes on each image, after applying the MAGZP zero point. After the offset is applied, our magnitudes agree with the catalog to within 0.009\,mag in every 0.5\,mag bin of the injected range, in each band (Figure~\ref{fig:saturation}, right).

We next examine whether the difference between the 2MASS PSC magnitudes and our PSF magnitudes depends on magnitude (Figure~\ref{fig:saturation}, right). Over the faint part of the magnitude range, the residual changes by about 0.01 mag. At the bright end, the residual bends away from this nearly constant level. To locate the bend, we use the two-piece fit of Section~\ref{sec:pscmethod}. That fit is flat on the faint side and a straight line on the bright side, and the two pieces join at a fitted break magnitude. The fit puts the break at $J = 8.50$~mag, $H = 8.25$~mag, and $K_s = 7.61$~mag. These breaks are 0.66, 0.55, and 0.66 mag brighter than the median read-flag knee ($J = 9.16$~mag, $H = 8.80$~mag, $K_s = 8.27$~mag), which, rounded down faintwards to the 0.2\,mag grid,  sets the bright end of each injected range ($J = 9.2$~mag, $H = 9.0$~mag, $K_s = 8.4$~mag). Brightward of the break, the residual falls by 0.59, 0.64, and 0.57 mag per magnitude. In the 0.2\,mag bin at each injected bright end, the median residual is $-$0.005, +0.000, and $-$0.003\,mag in $J$, $H$, and $K_s$, on the plateau. After the per-image offset is applied, the residual faintward of the break is flat, at $-$0.004, +0.000, and $-$0.004\,mag in $J$, $H$, and $K_s$. Because the residual is catalog minus ours, a falling residual means that our magnitude is fainter than the catalog's. This is the direction expected if bright stars saturate on the Atlas Images. Our pipeline applies no correction for such saturation.

Finally, we measure how flat the residual is over the whole comparison range of $J = 9.2$--15.7~mag, $H = 9.0$--14.0~mag, and $K_s = 8.4$--13.9~mag. We bin the residual in 0.5 mag bins of catalog magnitude and keep the magnitude bins holding at least 20 stars. The binned median residual stays between $-$0.004 and +0.008 mag in $J$ (13 magnitude bins covering 9.2--15.7~mag), $-$0.001 and +0.009 mag in $H$ (10 magnitude bins, 9.0--14.0~mag), and $-$0.005 and +0.007 mag in $K_s$ (11 magnitude bins, 8.4--13.9~mag). The standard deviation of the binned medians is 0.004, 0.003, and 0.003 mag. We find that the catalog magnitudes and our PSF magnitudes agree in their magnitude dependence to better than 0.01 mag. The per-image offset follows the crowding only weakly. Over the 1,735 images, its Spearman rank correlation with the image's median mapped bias (Section~\ref{sec:density}) is $\rho = -0.156$ in $J$, $-0.044$ in $H$, and $+0.052$ in $K_s$, and with the catalog source counts of Section~\ref{sec:density} it is $+0.108$, $-0.098$, and $-0.136$. A small per-image offset therefore does not show that the 2MASS magnitudes of the calibration stars are free of crowding bias, and a zero point tied to 2MASS stars in crowded fields can still inherit the mapped bias (Section~\ref{sec:prime}). Nor does the agreement between the two pipelines show that either is free of crowding bias, because both measure the same blended exposures and can be biased in the same way. The per-image offset is therefore of limited use as a diagnostic of the crowding bias. The residuals of individual stars scatter about the binned median with a robust standard deviation of 0.047, 0.052, and 0.051 mag. Their 16th to 84th percentile ranges are $-$0.047 to +0.058, $-$0.052 to +0.062, and $-$0.052 to +0.056 mag.

\subsection{The bias maps}\label{sec:maps}
The bias maps combine the cells of all images into one picture of the sky. Each cell has a mapped bias at every magnitude bin that its image carries; some images lack the faintest magnitude bins, as described below. We place the cells of all images on one sky grid and compute an unweighted average where images overlap. The result is a map of the bias across the sky. Figure~\ref{fig:maps} shows these maps in $J$, $H$, and $K_s$ at three magnitude bins per band. The first is the brightest injected magnitude bin. The second is the magnitude bin where the footprint median bias becomes more negative than $-0.10$~mag. The third is the faintest magnitude bin that at least 1,700 of the 1,735 images keep after the blank-frame cut described below. These magnitude bins are $J = 9.2$, 14.0, and 14.6~mag; $H = 9.0$, 13.0, and 13.6~mag; and $K_s = 8.4$, 12.4, and 13.2~mag.

The bias of each cell is a median over the synthetic stars recovered in it, so we first check how many stars each cell has. Section~\ref{sec:injection} sets a stopping rule for each (cell, magnitude bin) combination. Under that rule, we keep injecting synthetic stars into a (cell, magnitude bin) until one of two limits is reached. The first limit is its target number of recovered synthetic stars (100). The second is the injection cap (2,000 injected stars). The median number of recovered stars per cell is 100 at every magnitude bin of every band. No cell has fewer than 23. Only in the faintest magnitude bins do a few cells reach the cap. These are 72 of the 2,218,000 measured (cell, magnitude bin) combinations in $J = 13.2$--16.0~mag, 124 of the 1,437,700 in $H = 13.0$--15.0~mag, and 232 of the 1,513,800 in $K_s = 12.4$--14.4~mag.

At the faint end, some images lack some magnitude bins. Before injection, each image drops the faint magnitude bins that lie below its blank-frame detection limit (Sections~\ref{sec:injection} and \ref{sec:dmodel}). All 1,735 images carry every magnitude bin up to $J = 14.4$~mag, $H = 13.4$~mag, and $K_s = 12.4$~mag. At fainter magnitude bins, fewer images carry each magnitude bin (Table~\ref{tab:bias}). The area covered therefore shrinks from 54.33\,deg$^{2}$ to 17.38\,deg$^{2}$ at $J = 16.0$~mag, 6.63\,deg$^{2}$ at $H = 15.0$~mag, and 11.96\,deg$^{2}$ at $K_s = 14.4$~mag. The images that drop out first lie in different places in each band. The 21 images without the $K_s = 13.2$~mag bin lie on the Galactic plane. Their median $|b|$ is $0.15^\circ$, compared with $1.56^\circ$ for all images. In contrast, the 52 images without $H = 13.8$~mag have a median $|b|$ of $1.35^\circ$, and the 47 without $J = 14.8$~mag have $1.66^\circ$. The images that remain at these faint magnitude bins are therefore a selected subset. Footprint-wide statistics at these magnitude bins describe that subset only.

In all three bands the mapped bias is negative almost everywhere, where the stars are measured brighter than they were injected. Even in the magnitude bin where cells with positive bias are most common, only 0.8\% ($J$), 0.4\% ($H$), and 0.4\% ($K_s$) of the cells are positive. The other magnitude bins have fewer positive cells. At the brightest injected magnitude bin ($J = 9.2$~mag, $H = 9.0$~mag, $K_s = 8.4$~mag), the footprint median is $-$0.004 mag in $J$, $-$0.007 in $H$, and $-$0.007 in $K_s$. The 16th to 84th percentiles over cells at that magnitude bin are $-$0.006 to $-$0.002, $-$0.011 to $-$0.005, and $-$0.011 to $-$0.005. At the magnitude bins that all images carry, the size of the mapped bias grows monotonically toward fainter magnitudes (Section~\ref{sec:biasmag}).

The bias is not spread evenly over the sky. In the $J$ and $H$ maps of Figure~\ref{fig:maps}, the bias is concentrated in two lobes, one south and one north of the Galactic plane. In the $K_s$ maps, the inner plane is as biased as the lobes. Section~\ref{sec:strips} quantifies this pattern by Galactic latitude.

\subsection{Bias against magnitude over all cells}\label{sec:biasmag}
\begin{figure*}
\centering
\includegraphics[width=\textwidth]{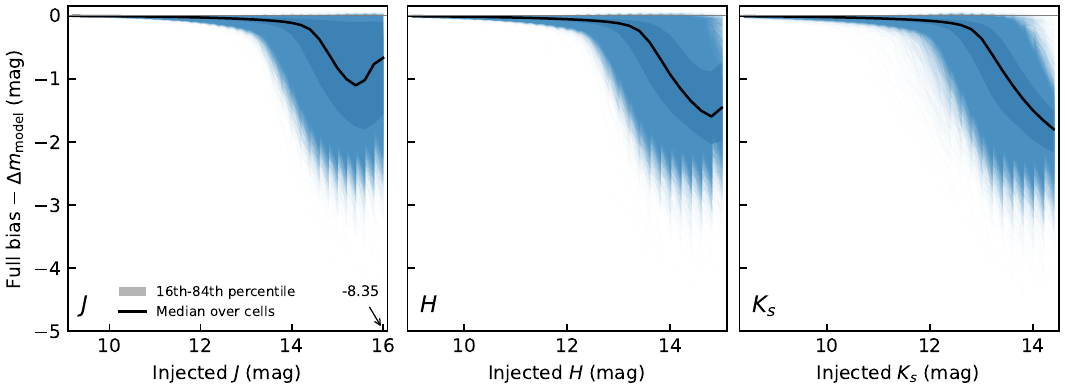}
\caption{Mapped bias (Section~\ref{sec:dmodel}) against injected magnitude, one line for each of the 173,500 cells of the 1,735 images per band. The black line is the median over cells at each magnitude bin, and the darker band spans the 16th to 84th percentiles (the $p_{16}$ and $p_{84}$ columns of Table~\ref{tab:bias}). The three panels share one vertical scale. One $J$ cell value, $-8.35$~mag at $J = 16.0$~mag, lies below it and is marked by an arrow. That cell contains a star with $J = 2.96$~mag in the 2MASS Point Source Catalog, which our PSF photometry measures at $J = 7.65$~mag. At $J = 16.0$~mag, 12 of the 23 synthetic stars recovered in the cell are matched to this star (Section~\ref{sec:recovery}), so the median measured magnitude, and hence the bias, is set by it.\label{fig:biasmag}}
\end{figure*}

Over the whole footprint, the size of the bias grows with magnitude in every band. Table~\ref{tab:bias} and Figure~\ref{fig:biasmag} give several statistics for every magnitude bin of every band. These statistics are the footprint median of the mapped bias and its 16th and 84th percentiles over cells. They also include the fractions of cells with mapped bias below $-$0.05, $-$0.10, $-$0.20, and $-$0.50\,mag. Finally, they include the median completeness, the fraction of injected synthetic stars that are recovered. Table~\ref{tab:bias} also gives the standard error of the footprint median. This standard error is at most 0.0005\,mag up to $J = 12.6$~mag, $H = 12.2$~mag, and $K_s = 11.8$~mag. It is 0.004\,mag or more from $J = 14.4$~mag, $H = 13.4$~mag, and $K_s = 12.8$~mag onward. At those faint magnitude bins, the third decimal of the median is not significant.

We describe how the bias grows by the magnitude at which the footprint median first passes a given level --- that is, first becomes more negative than this level. Table~\ref{tab:passmag} lists these magnitude bins for levels of $-$0.05, $-$0.10, $-$0.20, and $-$0.50\,mag, together with the most negative footprint median in each band. The three bands therefore reach the same median bias at magnitudes that differ by 1.0\,mag between $J$ and $H$ and by 0.6\,mag between $H$ and $K_s$. At fainter magnitudes, the median keeps growing in size until its most negative value (Table~\ref{tab:passmag}). After those magnitude bins, the $J$ and $H$ medians turn back toward zero. Those faintest magnitude bins are carried by only part of the footprint (Section~\ref{sec:maps}). The turn in $J$ comes from which images remain, because the images that keep the faintest magnitude bins are among the least biased. 

\begin{table*}
\caption{Magnitude bin at which the footprint median of the mapped bias first passes each level, and the most negative footprint median\label{tab:passmag}}
\begin{center}
\scriptsize
\begin{tabular}{lccc}
\hline\hline
Level & $J$ & $H$ & $K_s$ \\
\hline
$-$0.05 mag & 13.0 & 12.0 & 11.4 \\
$-$0.10 mag & 14.0 & 13.0 & 12.4 \\
$-$0.20 mag & 14.4 & 13.4 & 12.8 \\
$-$0.50 mag & 14.8 & 13.8 & 13.2 \\
\hline
Most negative median (mag) & $-$1.104 at 15.4 & $-$1.597 at 14.8 & $-$1.799 at 14.4 \\
\hline
\end{tabular}
\end{center}
\par\noindent{\footnotesize Magnitude bins are given in mag of injected magnitude.}
\end{table*}

The bias varies strongly from cell to cell. Consider the magnitude bins where the footprint median first passes $-$0.10\,mag. At these magnitude bins, the 16th to 84th percentile range over all cells is $-$0.303 to $-$0.043\,mag at $J = 14.0$~mag. It is $-$0.283 to $-$0.059 at $H = 13.0$~mag, and $-$0.233 to $-$0.061 at $K_s = 12.4$~mag. Suppose one applied a single correction, the same for every cell of the footprint, at these magnitudes. That correction would be incorrect by 0.2\,mag or more for 15\%, 13\%, and 10\% of the cells in $J$, $H$, and $K_s$, respectively. It would be incorrect by more than 0.1\,mag for 27\%, 25\%, and 20\% of the cells. The correction must therefore be applied per cell.

Part of the faint-end bias does not come from crowding. Near the detection limit, noise makes some synthetic stars look brighter and some fainter than they really are. Only the brightened ones are detected, so the detected stars are measured too bright on average, even when they have no neighbors. The blank frame of Section~\ref{sec:dmodel} measures this effect alone, because it has noise but no stars. On each image, $\Delta m_{\rm model}(m)$ is the median offset of synthetic stars recovered on the blank frame at magnitude $m$, and its reference value is $\Delta m_{\rm model}$ at the bright reference magnitude bin. We take the median over images of $\Delta m_{\rm model}(m)$ minus its reference value as the size of this selection. We compare it with the mapped footprint median at the same magnitude bin. The selection is $-$0.013\,mag at $J = 14.4$~mag, compared with a mapped median of $-$0.216. It is $-$0.166 compared with $-$0.832 at $J = 15.0$~mag, and $-$0.322 compared with $-$0.668 at $J = 16.0$~mag. In $H$ and $K_s$, it is $-$0.468 compared with $-$1.351 at $H = 14.4$~mag, and $-$0.719 compared with $-$1.799 at $K_s = 14.4$~mag. The blank-frame selection is therefore 0.06--0.07 of the mapped median at the magnitude bins where that median first passes $-$0.20\,mag. At the faintest magnitude bins, it is up to 0.48 of the mapped median.

Our maps use all recovered synthetic stars, including those that carry a SExtractor flag. The zero-flag rule of Section~\ref{sec:recovery} instead restricts each cell to stars with no SExtractor flag. Under the zero-flag rule, the size of the footprint median is smaller than with all recovered stars at every magnitude bin, and less than half as large at the magnitude bins given next. At the magnitude bins where the footprint median first passes $-$0.10\,mag, the zero-flag median is $-$0.048\,mag at $J = 14.0$~mag, $-$0.048 at $H = 13.0$~mag, and $-$0.046 at $K_s = 12.4$~mag. Using all recovered stars, the medians at the same magnitude bins are $-$0.114, $-$0.120, and $-$0.115. The flagged stars, chiefly deblended blends, are therefore measured brighter than the unflagged ones. Excluding them would understate the bias.

At the brightest magnitude bin, crowding barely biases the photometry. The median bias of an image, taken over its 100 cells, should therefore be nearly the same on every image. Differences between images at this magnitude bin come instead from the pipeline itself, through each image's PSF model, sampling, and noise. These pipeline effects are what $\Delta m_{\rm model}$ measures. Without the $\Delta m_{\rm model}$ subtraction, the per-image medians at $H = 9.0$~mag have a robust standard deviation over the images of 0.0045\,mag. Their differences follow each image's blank-frame $\Delta m_{\rm model}$ (Section~\ref{sec:dmodel}). After each image's $\Delta m_{\rm model}$ is subtracted, we again compute the robust standard deviation of the per-image medians over the 1,735 images. We do so at the brightest magnitude bin ($J = 9.2$~mag, $H = 9.0$~mag, $K_s = 8.4$~mag). It is 0.0014\,mag in $J$, 0.0019 in $H$, and 0.0017 in $K_s$. We compare this with the scatter between the cells within one image, whose median over images is 0.0013, 0.0022, and 0.0021\,mag. The two scatters are about the same. After the subtraction, the images therefore agree with one another to within the scatter of their own cells. We adopt 0.0014--0.0019\,mag as the image-to-image systematic uncertainty of the maps at the bright end. At fainter magnitudes, the per-image medians scatter more as the bias itself grows. Their robust standard deviations are 0.0156, 0.0464, and 0.1736\,mag at $H = 12.0$, 13.0, and 13.4~mag, respectively.
\subsection{Bias by Galactic latitude}\label{sec:strips}
The bias maps are organized relative to the Galactic plane (Section~\ref{sec:maps}), so we also summarize the bias as a function of Galactic latitude. We divide the cells into strips of absolute Galactic latitude $|b|$. Each cell goes into the strip that contains the latitude of its center. For each strip, band, and magnitude bin, we take the median of the mapped bias over the cells in the strip, which we call the strip median. For each strip and band, we then find the first magnitude bin at which the strip median becomes more negative than $-$0.05, $-$0.10, and $-$0.20\,mag (Table~\ref{tab:strips}).

\begin{table*}
\caption{First magnitude bin at which the median bias in each Galactic-latitude strip
passes $-0.05$, $-0.10$, and $-0.20$ mag\label{tab:strips}}
\begin{center}
\footnotesize
\begin{tabular}{lrccccccccc}
\hline\hline
Strip in $|b|$ & $N_{\rm cells}$ &
\multicolumn{3}{c}{$J$} & \multicolumn{3}{c}{$H$} & \multicolumn{3}{c}{$K_s$} \\
\cline{3-5} \cline{6-8} \cline{9-11}
(deg) &  &
$-0.05$ & $-0.10$ & $-0.20$ &
$-0.05$ & $-0.10$ & $-0.20$ &
$-0.05$ & $-0.10$ & $-0.20$ \\
\hline
$<0.5$     & 27,845 & 14.6 & 15.6 & 16.0 & 12.4 & 13.4 & 14.0 & 11.4 & 12.4 & 12.8 \\
0.5--1     & 27,965 & 13.6 & 14.6 & 15.0 & 12.0 & 13.0 & 13.4 & 11.2 & 12.2 & 12.8 \\
1--2       & 55,782 & 12.6 & 13.6 & 14.2 & 11.6 & 12.6 & 13.2 & 11.2 & 12.2 & 12.6 \\
2--3       & 48,621 & 12.6 & 13.6 & 14.2 & 11.8 & 12.8 & 13.4 & 11.6 & 12.6 & 13.0 \\
$\geq3$    & 13,287 & 12.8 & 13.8 & 14.2 & 12.0 & 13.2 & 13.6 & 11.8 & 12.8 & 13.4 \\
\hline
\end{tabular}
\end{center}
\par\noindent{\footnotesize Each entry is the injected magnitude (mag) of the first 0.2 mag bin at which
the median bias over the strip's cells, relative to each image's blank-frame reference,
passes the stated threshold. A cell is assigned to a strip by the Galactic latitude of its
center; $N_{\rm cells}$ is the number of cells in the strip, from the 1,735 images per band.}
\end{table*}

The order of the bands found over the whole footprint in Section~\ref{sec:biasmag} holds in every strip (Table~\ref{tab:strips}). In each strip, a given median bias is reached at the brightest magnitude in $K_s$, at a fainter magnitude in $H$, and at the faintest magnitude in $J$. For the $-$0.10\,mag threshold, the $H$ magnitude is 0.6--2.2\,mag brighter than the $J$ magnitude, and the $K_s$ magnitude is 0.2--1.0\,mag brighter than the $H$ magnitude. The way the bias depends on latitude, however, differs between the bands. We call the strip nearest the Galactic plane ($|b| < 0.5^\circ$) the ``plane strip.'' In $J$, the plane strip is the least biased of the five strips at every magnitude bin. At $J = 14.0$~mag, the plane-strip median is $-$0.039\,mag. The medians of the $1^\circ$--$2^\circ$ strip and of the strip beyond $3^\circ$ are $-$0.166 and $-$0.144\,mag at the same magnitude bin. The $-$0.10\,mag threshold is reached 2\,mag fainter in the plane strip than in the $1^\circ$--$2^\circ$ strip. In $H$, the plane strip is also the least biased. There, each of the three thresholds is reached 0.2--0.8\,mag fainter than in the other strips. In $K_s$, the plane strip lies between the other strips. At $K_s = 13.0$~mag, its median is $-$0.355\,mag. This median is less biased than those of the two strips between $0.5^\circ$ and $2^\circ$, which are $-$0.513 and $-$0.596\,mag. It is more biased than those of the two strips beyond $2^\circ$, which are $-$0.248 and $-$0.124\,mag. At some magnitude bins, the cells within one strip differ from each other by more than the strip medians differ between strips. For example, at $J = 13.6$~mag the cells of the $1^\circ$--$2^\circ$ strip have a median of $-$0.104\,mag. Their 16th to 84th percentile range runs from $-$0.195 to $-$0.056\,mag, a width of 0.14\,mag. By comparison, the medians of all five strips at this magnitude bin span only 0.073\,mag.

\subsection{The recovery rule at the faint end}\label{sec:neighbor}
At the faint end, the footprint median bias grows much faster with magnitude than it does at brighter magnitude bins (Table~\ref{tab:bias}). To find out why, we studied one crowded $J$ image (980716s\_s067\_0044) in detail. For this image we used the per-detection tables (Section~\ref{sec:products}), which list every detection within the matching radius of each injected position. The image has 10,000 recovered synthetic stars in each 0.2\,mag bin. On this image, the median measured magnitude of the recovered synthetic stars stops following the injected magnitude. For stars injected at $J = 13.2$, 13.4, and 13.6~mag, the median measured magnitude is 13.00, 13.05, and 13.04~mag, respectively. For stars injected at $J = 13.8$, 14.0, 14.2, 14.4, and 14.6~mag, it is 12.95, 12.86, 12.76, 12.68, and 12.61~mag. From $J = 13.6$ to 14.6~mag, synthetic stars injected fainter come out brighter. Over these six magnitude bins, the median measured magnitude goes from 13.04 to 12.61~mag.

The cause is the recovery rule. A synthetic star counts as recovered if any detection lies within the matching radius of its injected position, even a detection centered on a real star. The matching radius is half the image's median FWHM. To test this explanation, we split the recovered synthetic stars into two groups. A star has a neighbor if the image already held a detection within one FWHM of the injected position before the synthetic star was added. For stars without such a neighbor, the median measured magnitude grows steadily fainter as the injected magnitude grows fainter. It goes from 13.25~mag for stars injected at $J = 13.4$~mag to 13.44~mag for stars injected at $J = 14.6$~mag. For stars with a neighbor, the median measured magnitude stays at 12.30--12.36~mag for every injected magnitude from $J = 13.2$ to 14.6~mag. For these stars, the pipeline is measuring the neighbor. The fraction of recovered stars that have a neighbor is about 0.26 from $J = 11.2$ to 13.0~mag, and it grows to 0.787 at $J = 14.6$~mag. At $J = 14.0$~mag and fainter, the neighbor is brighter than the injected star in essentially every case.

We confirmed this with a second test at $J = 14.6$~mag. At the position of each synthetic star, we measured the image twice: once with that synthetic star added and once without it. Of the 646 recovered synthetic stars, 407 lay on a detection that was present even without them. For these 407 stars, adding the synthetic star changed the magnitude of that detection by a median of only $-$0.092\,mag. The median bias of these 407 stars is $-$2.489\,mag. The median bias of the other 239 stars, which lay at positions with no prior detection, is $-$1.348\,mag. The recovery rule of Section~\ref{sec:recovery} thus assigns the neighbor's detection to the synthetic star. The bias it records is then the measured magnitude of the brighter neighbor minus the injected magnitude of the faint synthetic star, which itself was never measured.

Because the recovery rule can assign a brighter neighbor's detection to a faint synthetic star, we also recompute the completeness of Section~\ref{sec:completeness} under a stricter rule. This rule additionally requires the measured magnitude to lie within 0.75\,mag of the injected magnitude, which is the criterion used by VVV (Section~\ref{sec:earlier}). In $J$ and $H$, we use the per-star tables of 1,734 of the 1,735 images. Under the stricter rule, the median completeness is 0.348 at $J = 14.4$~mag and 0.375 at $H = 13.2$~mag. It falls below 
1/2 at $J = 14.2$~mag and $H = 13.0$~mag, which is 0.2\,mag brighter than under our rule. In $K_s$, we use the per-star tables of all 1,735 images. Under the stricter rule, the median completeness is 0.388 at $K_s = 12.6$~mag. It falls below 
1/2 at $K_s = 12.4$~mag, which is also 0.2\,mag brighter than under our rule.

\subsection{Cells with positive bias}\label{sec:positive}
A positive mapped bias means that a star is measured fainter than it was injected. Light from unresolved or resolved neighbors makes stars appear too bright, so a star measured too faint needs another explanation. No image has a positive mean or median mapped bias, taken over its cells, in any magnitude bin of any band. At the brightest magnitude bins, the image means closest to zero are $-$0.0011\,mag at $J = 9.2$~mag, $-$0.0028\,mag at $H = 9.0$~mag, and $-$0.0042\,mag at $K_s = 8.4$~mag. Individual cells do exceed +0.05\,mag, but only at the faint end and only in small numbers. No cell exceeds +0.05\,mag at any magnitude bin brighter than $J = 13.4$~mag, $H = 12.0$~mag, or $K_s = 11.6$~mag. In any single magnitude bin, at most 10 of 168,800 cells exceed +0.05\,mag in $J$ (at $J = 14.8$~mag). In $H$, at most 13 of 142,600 cells do so (at $H = 14.2$~mag), and in $K_s$, at most 20 of 173,200 (at $K_s = 12.6$~mag).

To find where these positive cells come from, we examined 186 of the 498 cells whose raw bias exceeded +0.05\,mag. The raw bias is the bias before the blank-frame constant $\Delta m_{\rm model}$ is subtracted. The 186 cells come from three of the separately run magnitude ranges: $H = 11.0$--12.8~mag, $H = 13.0$--15.0~mag, and $K_s = 12.4$--14.4~mag. In every one of these cells, the synthetic stars sit in a local dip of the sky. SExtractor estimates the sky background in a grid of 16 px boxes, called the mesh (Section~\ref{sec:pipeline}), and from these boxes it estimates the background at each pixel. On the real image before injection, we sum the pixels within 3 px of each synthetic star's position and subtract this mesh background. In the 186 cells, the median of this background-subtracted sum is $-$33.6 data numbers (the raw pixel units of the image), so these pixels are fainter than the background estimate. In the other 17,514 cells of the same images and magnitude bins, the median is +121.7 data numbers, and only 1.6\% of these cells have a sum below zero. Because the local sky at these positions lies below the mesh background, subtracting the mesh background removes part of the synthetic star's flux, and the star is measured too faint. We computed from the image the magnitude offset that this flux deficit would produce in a 3 px aperture. It matches the measured offset of the aperture magnitude with a correlation coefficient of $r = +0.998$ over all 17,700 cells. We report the positive cells as measured, and the products apply no correction to them.

\subsection{Completeness}\label{sec:completeness}\label{sec:compmaps}
Crowding also causes some synthetic stars to be lost during the recovery process. The completeness measures this loss. It is the fraction of the injected synthetic stars that are recovered. The same artificial-star test products give the completeness of every cell at every magnitude bin. We first give the median completeness over all cells of the footprint at the three magnitude bins per band shown in Figure~\ref{fig:maps}. In $J$, it is 1.000, 0.575, and 0.340 at $J = 9.2$, 14.0, and 14.6~mag, respectively. In $H$, it is 0.990, 0.510, and 0.287 at $H = 9.0$, 13.0, and 13.6~mag. In $K_s$, it is 0.990, 0.515, and 0.228 at $K_s = 8.4$, 12.4, and 13.2~mag. This median completeness first falls below 1/2
at $J = 14.4$~mag (0.437), $H = 13.2$~mag (0.450), and $K_s = 12.6$~mag (0.461). At these magnitude bins, 58.4\% ($J$), 62.3\% ($H$), and 61.6\% ($K_s$) of the cells have a completeness below 1/2.
At the same magnitude bins, the footprint median of the mapped bias is $-$0.216 ($J$), $-$0.158 ($H$), and $-$0.147\,mag ($K_s$). These completeness values describe how often this pipeline, on these images, detects a star of the injected magnitude under the recovery rule of Section~\ref{sec:recovery}. They are not the completeness of the 2MASS catalog.

We map the completeness in the same way as the bias. Spatial completeness maps from artificial-star tests have been made before; for example, \citet{Shariat2026} mapped the completeness of their Hubble Space Telescope (HST) photometry of M51 in $40 \times 40$ spatial bins and found the least complete regions mainly in the spiral arms and the galactic nucleus. For each cell and magnitude bin, the completeness is the number of synthetic stars recovered divided by the number injected (Section~\ref{sec:recovery}). We rasterize these cell values onto the grid of Section~\ref{sec:products} and average them where images overlap. We built 97 completeness maps, one at each magnitude bin of the bias maps (35 in $J$, 31 in $H$, and 31 in $K_s$); Figure~\ref{fig:compmaps} shows them at the three magnitude bins per band of Figure~\ref{fig:maps}. At the brightest magnitude bin, the median completeness over cells is 1.000 in $J$, 0.990 in $H$, and 0.990 in $K_s$, and the median of every latitude strip of Section~\ref{sec:strips} is at least 0.990. At fainter magnitude bins, the completeness varies across the sky. In $J$ and $H$, it is highest near the Galactic plane. At $J = 14.0$~mag, the median completeness is 0.840 in cells with $|b| < 0.5^\circ$ and 0.476--0.510 in the three strips with $|b| \geq 1^\circ$. At $H = 13.0$~mag, these medians are 0.662 and 0.439--0.508. In $K_s$, the plane is not more complete than the rest of the footprint: at $K_s = 12.4$~mag, the median is 0.521 in cells with $|b| < 0.5^\circ$ and 0.472--0.578 in the strips with $|b| \geq 1^\circ$. Cells with lower completeness have a more negative mapped bias. Over all cells of a magnitude bin, the Spearman rank correlation between completeness and mapped bias is +0.819 at $J = 14.0$~mag, +0.663 at $H = 13.0$~mag, and +0.542 at $K_s = 12.4$~mag. At the faintest magnitude bins of Figure~\ref{fig:compmaps}, it is +0.952 ($J = 14.6$~mag), +0.925 ($H = 13.6$~mag), and +0.923 ($K_s = 13.2$~mag). As in the bias maps, white areas at the faintest magnitude bins are images that do not carry the magnitude bin (Section~\ref{sec:maps}).

\subsection{Photometric uncertainties}\label{sec:photerr}
\begin{figure*}
\centering
\includegraphics[width=\textwidth]{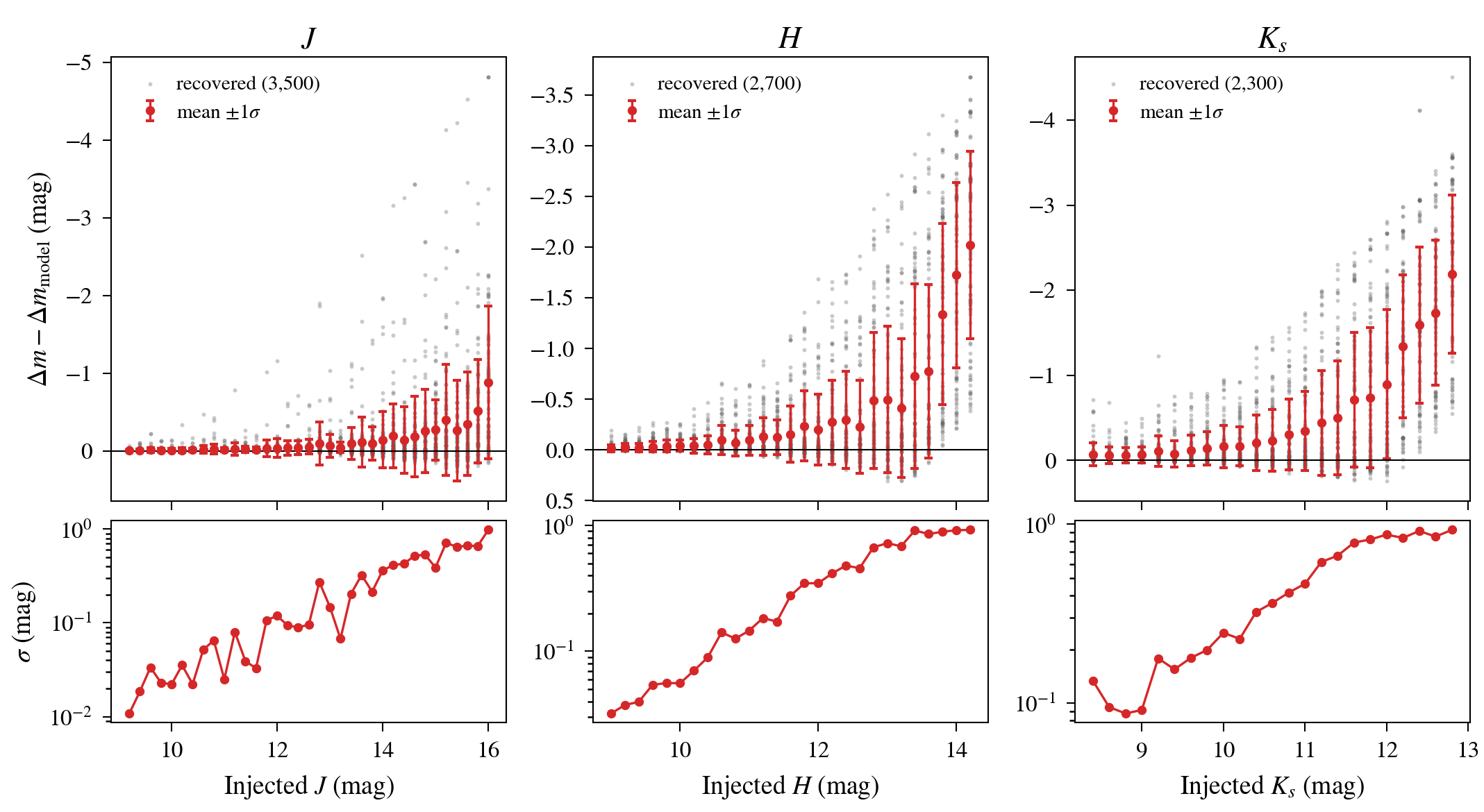}
\caption{Synthetic stars recovered in one cell of image 001008s\_s014\_0233, centered at $(l, b) = (-0.077^\circ, -0.239^\circ)$, in $J$, $H$, and $K_s$ (left to right), from the three magnitude-range runs of each band. {\it Top:} $\Delta m$ minus the image's $\Delta m_{\rm model}$ at the reference magnitude bin (Section~\ref{sec:dmodel}) for every recovered star (gray), with the mean and standard deviation $\sigma$ of each 0.2\,mag bin (red). {\it Bottom:} $\sigma$ of each magnitude bin, on a logarithmic scale. Each magnitude bin holds 100 recovered stars. This image carries magnitude bins down to $J = 16.0$, $H = 14.2$, and $K_s = 12.8$~mag.\label{fig:photerrcell}}
\end{figure*}

The same artificial-star tests also give the photometric uncertainty of a single star measured with our pipeline. For each (cell, magnitude bin), we take the standard deviation $\sigma$ of $\Delta m$ over the recovered synthetic stars, with no clipping. This $\sigma$ differs from the standard error of the median, $\sigma_{\rm cell}$ (Section~\ref{sec:recovery}). The variable $\sigma_{\rm cell}$ describes how well the bias of a cell is known, while $\sigma$ describes how far the measured magnitude of one star scatters. Because no star is clipped, the blends with brighter neighbors of Section~\ref{sec:neighbor} enter $\sigma$. Figure~\ref{fig:photerrcell} shows $\Delta m$ against injected magnitude for every recovered synthetic star in one cell, centered at $(l, b) = (-0.077^\circ, -0.239^\circ)$ on image 001008s\_s014\_0233. In this cell, $\sigma$ is 0.011\,mag at $J = 9.2$~mag and 0.364\,mag at $J = 14.0$~mag, each from 100 recovered stars.

\begin{figure*}
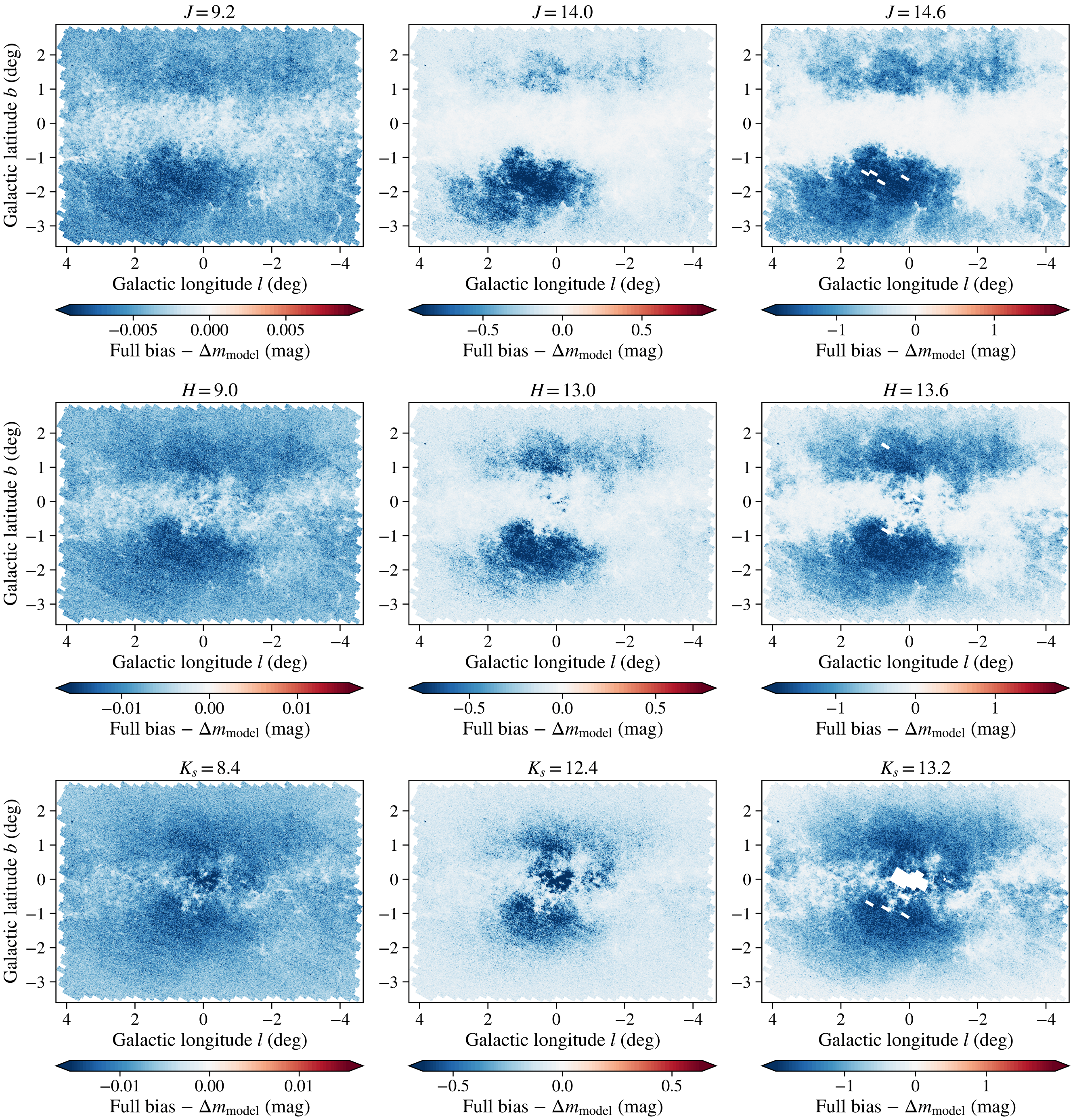

\centering
\includegraphics[width=\textwidth]{figures/fig_bias_maps_J_dmfixed.pdf}\\
\includegraphics[width=\textwidth]{figures/fig_bias_maps_H_dmfixed.pdf}\\
\includegraphics[width=\textwidth]{figures/fig_bias_maps_K_dmfixed.pdf}
\caption{Stitched bias maps in $J$ (top), $H$ (middle), and $K_s$ (bottom) at the brightest injected magnitude bin (the bright end of Table~\ref{tab:ranges}), the magnitude bin at which the footprint median bias first passes $-0.10$~mag, and the faintest magnitude bin measured on at least 1,700 of the 1,735 images. The maps are built as in Section~\ref{sec:products}. The quantity is the mapped bias (Section~\ref{sec:dmodel}). Each color bar gives this quantity, labeled Full bias $-$ $\Delta m_{\rm model}$, on a scale symmetric at the 98th percentile of the absolute value over the map's filled pixels, so that zero is the neutral color and the sign of every pixel can be read; positive values are rare (0.002--0.252\% of the filled pixels of a panel, the largest +0.087~mag at $H = 13.6$~mag), so most of the positive half of each bar is unused. White is sky not covered by an image that carries the magnitude bin.\label{fig:maps}}
\end{figure*}

\begin{figure*}
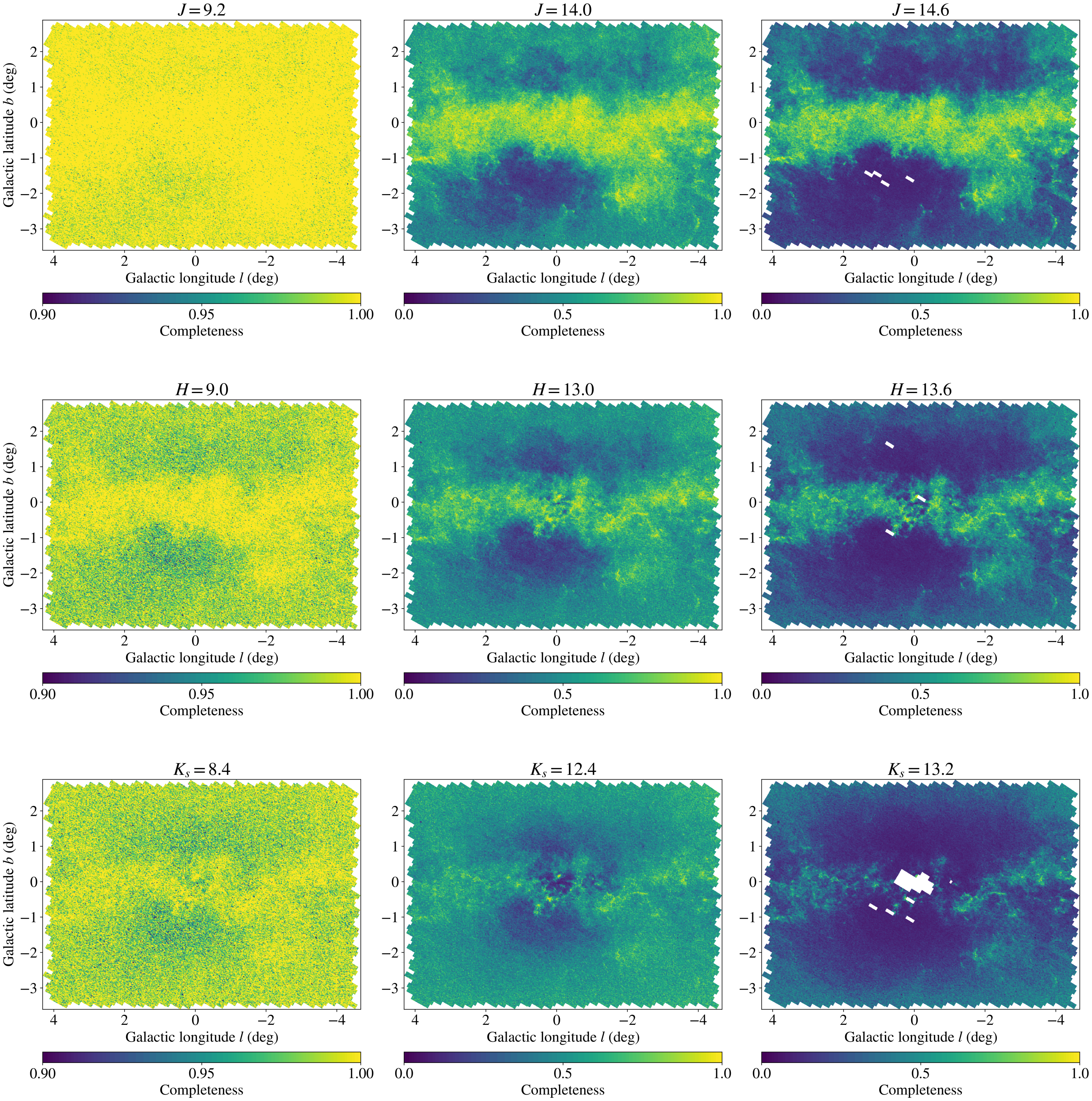

\centering
\includegraphics[width=\textwidth]{figures/fig_completeness_maps_J.pdf}\\
\includegraphics[width=\textwidth]{figures/fig_completeness_maps_H.pdf}\\
\includegraphics[width=\textwidth]{figures/fig_completeness_maps_K.pdf}
\caption{Stitched completeness maps in $J$ (top), $H$ (middle), and $K_s$ (bottom) at the magnitude bins of Figure~\ref{fig:maps}. The completeness of a cell is the number of synthetic stars recovered divided by the number injected, and the maps are built as in Section~\ref{sec:products}. The color scale runs from 0 to 1 on the middle and right panels. On the left panels, where the completeness is close to 1 everywhere, it runs from 0.9 to 1 so that the regions below 1 can be seen; the few pixels below 0.9 take the lowest color. White is sky not covered by an image that carries the magnitude bin.\label{fig:compmaps}}
\end{figure*}

\begin{figure*}
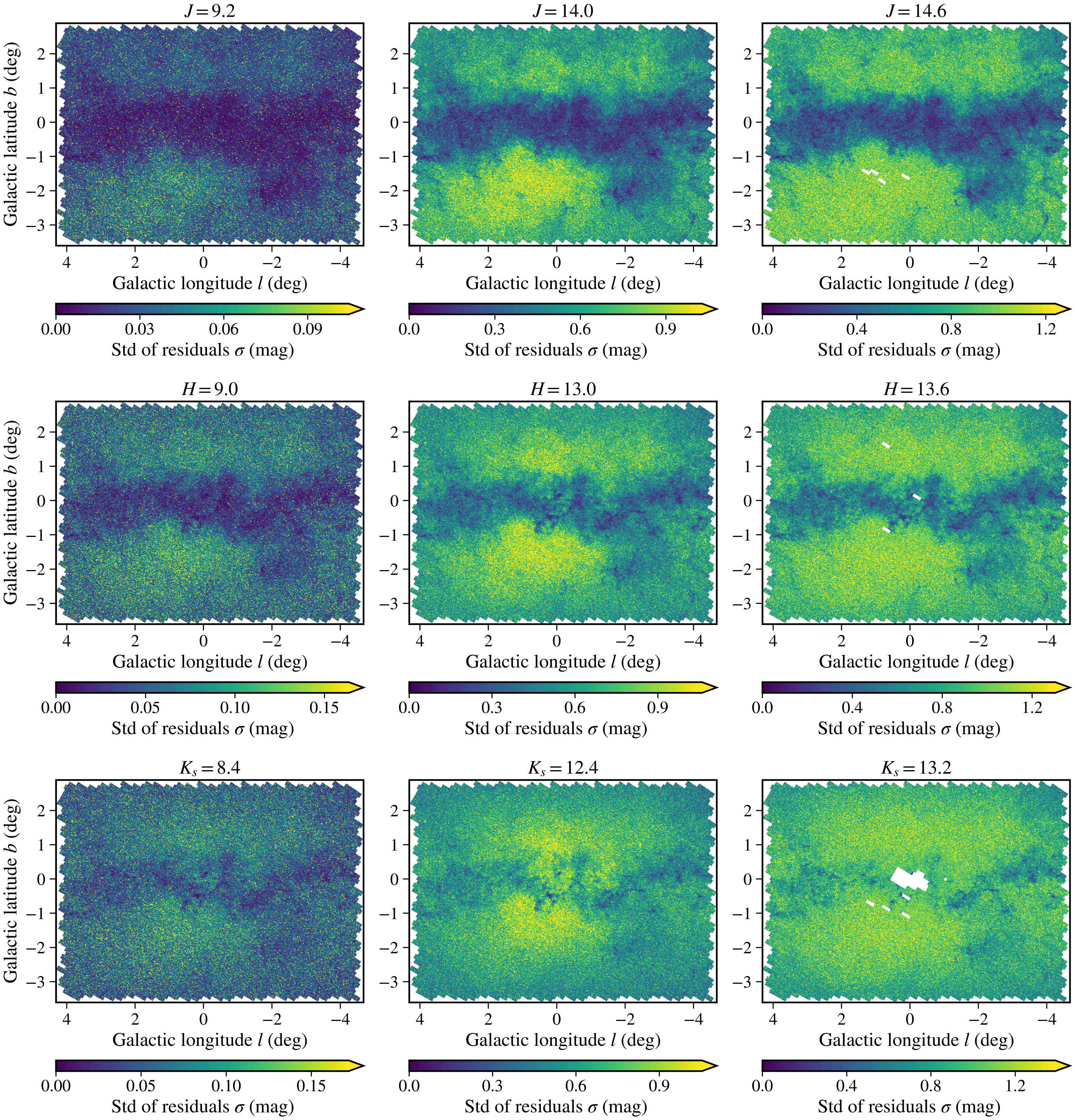

\centering
\includegraphics[width=\textwidth]{figures/fig_photerr_maps_J.pdf}\\
\includegraphics[width=\textwidth]{figures/fig_photerr_maps_H.pdf}\\
\includegraphics[width=\textwidth]{figures/fig_photerr_maps_K.pdf}
\caption{Stitched maps of the photometric uncertainty $\sigma$, the standard deviation of $\Delta m$ over the synthetic stars recovered in each cell (Section~\ref{sec:photerr}), in $J$ (top), $H$ (middle), and $K_s$ (bottom) at the magnitude bins of Figure~\ref{fig:maps}. The maps are built as in Section~\ref{sec:products}. Each color bar runs from 0 to the 98th percentile of the map's filled pixels. White is sky not covered by an image that carries the magnitude bin.\label{fig:photerrmaps}}
\end{figure*}

We map $\sigma$ in the same way as the bias (Section~\ref{sec:products}). Figure~\ref{fig:photerrmaps} shows the maps at the magnitude bins of Figure~\ref{fig:maps}. The median $\sigma$ over cells is 0.021, 0.529, and 0.740\,mag at $J = 9.2$, 14.0, and 14.6~mag, respectively. In $H$, it is 0.051, 0.597, and 0.836\,mag at $H = 9.0$, 13.0, and 13.6~mag. In $K_s$, it is 0.056, 0.611, and 0.936\,mag at $K_s = 8.4$, 12.4, and 13.2~mag. Each of these medians is taken over 171,400 to 173,500 cells, and every cell's $\sigma$ comes from at least 44 recovered stars. Like the bias, $\sigma$ is smallest near the Galactic plane in $J$ and $H$. At $J = 14.0$~mag, the median $\sigma$ is 0.234\,mag in cells with $|b| < 0.5^\circ$ and 0.609--0.632\,mag in the three strips with $|b| \geq 1^\circ$. At $H = 13.0$~mag, these medians are 0.423 and 0.573--0.690\,mag. In $K_s$, the plane is not the least scattered: at $K_s = 12.4$~mag, the median is 0.598\,mag in cells with $|b| < 0.5^\circ$ and 0.495--0.673\,mag in the strips with $|b| \geq 1^\circ$.

\begin{table*}
\caption{Injection ranges and products per band\label{tab:ranges}}
\begin{center}
\footnotesize
\begin{tabular}{lcccccc}
\hline\hline
Band & Knee & Bright end & SNR\,10 limit & Faint end & Magnitude bins & Number of measured biases\\
 & (mag) & (mag) & (mag) & (mag) &  & (one per cell per magnitude bin) \\
\hline
$J$   & 9.16 & 9.2 & 16.03 & 16.0 & 35 & 5,688,000 \\
$H$   & 8.80 & 9.0 & 15.11 & 15.0 & 31 & 4,907,700 \\
$K_s$ & 8.27 & 8.4 & 14.58 & 14.4 & 31 & 4,983,800 \\
\hline
\end{tabular}
\end{center}
\par\noindent{\footnotesize Knee: median read-flag knee over the images with a fitted knee (969 in $J$, 1,714 in $H$,
all 1,735 in $K_s$; Section~\ref{sec:pscmethod}). SNR\,10 limit: the shallowest scan's
magnitude at 
SNR = 10. The bright and faint ends follow from these as described in
Section~\ref{sec:injection}. Bins are 0.2\,mag wide; each image has 100 cells. The last column
counts the (cell, magnitude bin) combinations with a measured bias, summed over the images that reach
each magnitude bin (15,579,500 in total). In all three bands together, 3,464,808,385 synthetic stars
were injected and 1,557,944,200 recovered.}
\end{table*}

\section{Using the maps}\label{sec:use}

The maps can be used to correct the photometry of stars measured with our pipeline at a given position and magnitude in the Galactic bulge. A correction must recover a star's true magnitude from its measured magnitude, while the maps give the bias as a function of the true, injected magnitude. Two procedures address this difference. The first, which we recommend, inverts the relation between measured and injected magnitude in the star's cell (Section~\ref{sec:invert}). The second subtracts the bias of the star's cell read at the star's measured magnitude (Section~\ref{sec:intended}). Both rely on the same products, and both fail at faint magnitudes in crowded cells, for different reasons that we describe below.

\subsection{Inverting the measured magnitude}\label{sec:invert}
In each cell, the median measured magnitude of the recovered synthetic stars is a function of their injected magnitude, given by the injected magnitude plus the bias of the cell at that magnitude bin. Our recommended correction inverts this function: instead of asking how bright a star of known true magnitude will be measured, it asks which true magnitude would be measured, in the median, at the star's measured magnitude. We carry this out in five steps for each star.

\begin{figure}
\centering
\includegraphics[width=\columnwidth]{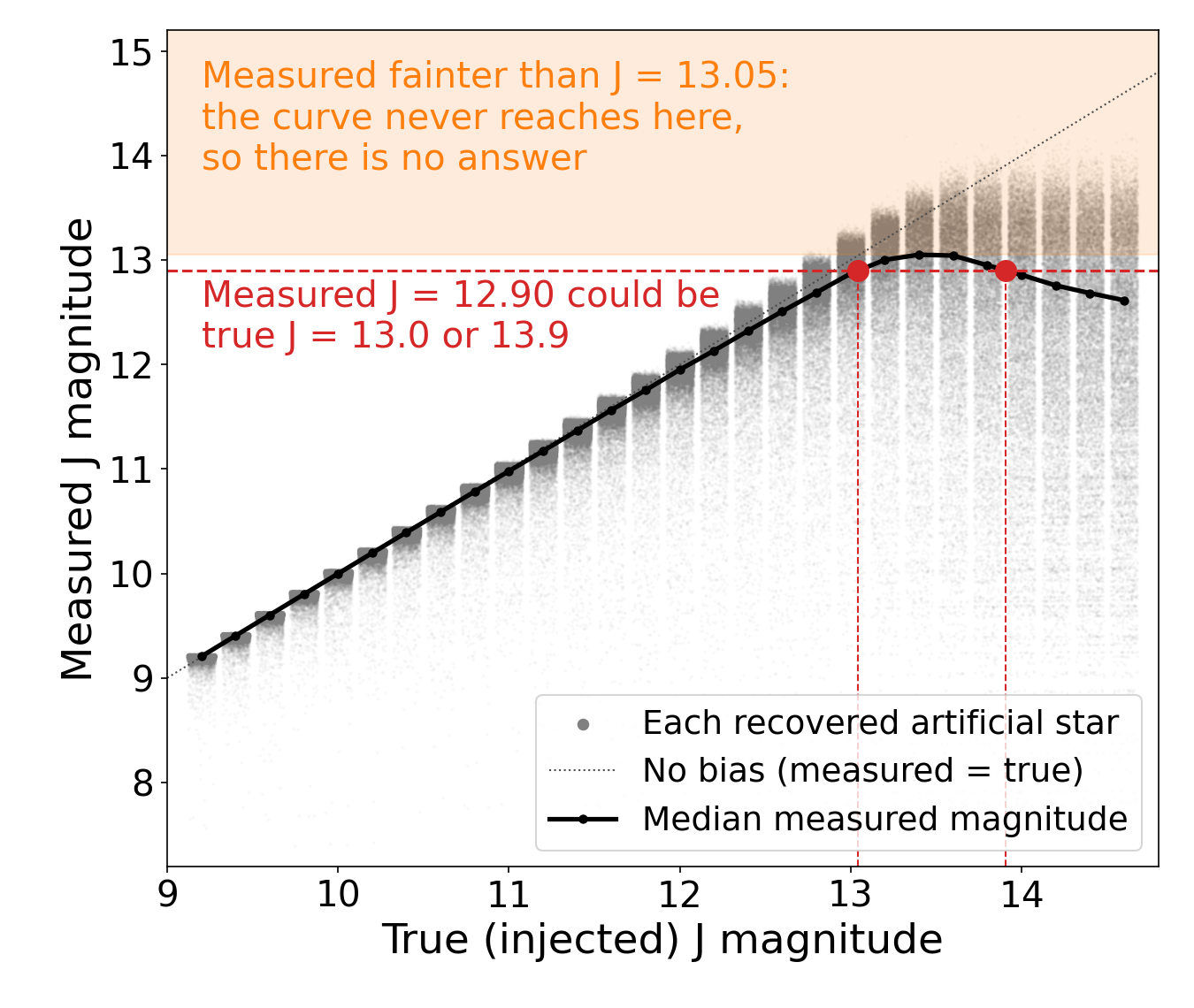}
\caption{Measured against injected $J$ magnitude for the 280,000 synthetic stars recovered on the crowded $J$ image 980716s\_s067\_0044 (gray points), from the three magnitude-range runs that together span $J = 9.2$--14.6~mag. The black line connects the median measured magnitude in each 0.2\,mag bin of injected magnitude, and the dotted line marks equal measured and injected magnitudes. The median measured magnitude reaches its maximum, $J = 13.05$~mag, at an injected $J = 13.4$~mag and becomes brighter at fainter injected magnitudes. A measured magnitude fainter than $J = 13.05$~mag (shaded) has no solution, and a measured $J = 12.90$~mag (red dashed lines) corresponds to injected magnitudes of both $J = 13.0$ and 13.9~mag.\label{fig:inversion}}
\end{figure}

\begin{enumerate}
    \item Select the star's cell. The star lies in one cell $c$ of one image. The per-image products (Section~\ref{sec:products}) give, for that cell, the bias $b_c(m_k)$ at each injected magnitude bin center $m_k$, where $k = 1, \ldots, N$ numbers the bins from bright to faint, 0.2\,mag apart. The bias $b_c(m_k)$ is the median of $\Delta m$ (Equation~1) over the synthetic stars recovered in cell $c$ at injected magnitude $m_k$.
    \item Predict the measured magnitude of each bin. We define $\mu_{c,k}$ as the median measured magnitude of the synthetic stars injected at $m_k$ and recovered in cell $c$ --- that is, the magnitude at which a star of true magnitude $m_k$ in that cell is measured, in the median. Because $b_c(m_k)$ is the median of measured minus injected magnitude, and every star in the bin has the same injected magnitude $m_k$, it follows that
    \begin{equation}
    \mu_{c,k} = m_k + b_c(m_k)\, .
    \end{equation}
    Where the bias is negative, as it is in almost every cell (Section~\ref{sec:positive}), $\mu_{c,k}$ is brighter than $m_k$. The pairs $(m_k, \mu_{c,k})$ trace the curve of median measured against injected magnitude for the cell (black line in Figure~\ref{fig:inversion}).
    \item Find the two bins that bracket the star. For a star with measured magnitude $m_{\rm meas}$, we find the adjacent bins $k$ and $k+1$ whose predicted measured magnitudes enclose it, $\mu_{c,k} \le m_{\rm meas} \le \mu_{c,k+1}$.
    \item Locate the star between the two bins. The fraction of the way from $\mu_{c,k}$ to $\mu_{c,k+1}$ at which the star's measured magnitude lies is
    \begin{equation}
    f = \frac{m_{\rm meas} - \mu_{c,k}}{\mu_{c,k+1} - \mu_{c,k}}, \qquad 0 \le f \le 1 .
    \end{equation}
    \item Assign the corrected magnitude. We place the star the same fraction $f$ of the way between the two injected bin centers,
    \begin{equation}
    m_{\rm corr} = m_k + f \left( m_{k+1} - m_k \right),
    \end{equation}
    and take $m_{\rm corr}$ as the star's corrected magnitude. The correction applied to the star is $m_{\rm corr} - m_{\rm meas}$, which is positive when the star was measured too bright.
\end{enumerate}

Steps 4 and 5 amount to linear interpolation between two calibration points. The artificial stars provide two injected magnitudes, each with the median magnitude at which it is measured. The measured magnitude of a real star lies between these two median measured magnitudes, at some fraction of the interval from the brighter one (for example, one quarter). Its corrected magnitude lies at the same fraction of the interval between the two injected magnitudes.

Unlike the correction of Section~\ref{sec:intended}, this procedure evaluates the bias at the corrected magnitude rather than at the measured one, so it follows the bias even where the bias grows quickly with magnitude.

The inversion has a unique answer only where the median measured magnitude increases monotonically with injected magnitude. Figure~\ref{fig:inversion} shows where this condition fails, on the crowded $J$ image of Section~\ref{sec:neighbor}, using all 280,000 synthetic stars recovered on that image between $J = 9.2$ and 14.6~mag. On this image, the median measured magnitude rises to a maximum of $J = 13.05$~mag at an injected $J = 13.4$~mag and then falls, to $J = 12.61$~mag at an injected $J = 14.6$~mag, because fainter synthetic stars are increasingly measured on brighter neighbors (Section~\ref{sec:neighbor}). A star measured fainter than $J = 13.05$~mag therefore has no solution, since no injected magnitude in the range produces such a median measured magnitude. A star measured between $J = 12.61$ and 13.05~mag has two solutions within the injected range: for example, a measured $J = 12.90$~mag corresponds to an injected $J = 13.0$~mag on the rising part of the curve and to an injected $J = 13.9$~mag on the falling part. On this image, the inversion is therefore unique only for stars measured brighter than $J = 12.61$~mag, which on the rising part of the curve corresponds to an injected $J = 12.72$~mag. The same check must be made in each cell, because the magnitude at which the curve turns over depends on the local crowding.

\subsection{Subtracting the bias at the measured magnitude}\label{sec:intended}
The maps provided here can be used to apply a correction to stars at a given position and magnitude in the Galactic bulge. The maps also say down to which magnitude that correction can be trusted. The bias of a star is its measured minus its injected magnitude, so a negative bias means that the star was measured too bright. The simplest alternative to the inversion of Section~\ref{sec:invert}, and the correction we test below, works as follows. For each star, we take the bias of the cell in which the star lies, read at the star's measured magnitude, and subtract that bias from the measured magnitude. Between magnitude bin centers, we interpolate the bias linearly in magnitude. A star measured up to 0.1\,mag beyond the first or last magnitude bin center receives the bias of that end magnitude bin. A star farther outside the range receives no correction.

\begin{figure*}
\centering
\includegraphics[width=\textwidth]{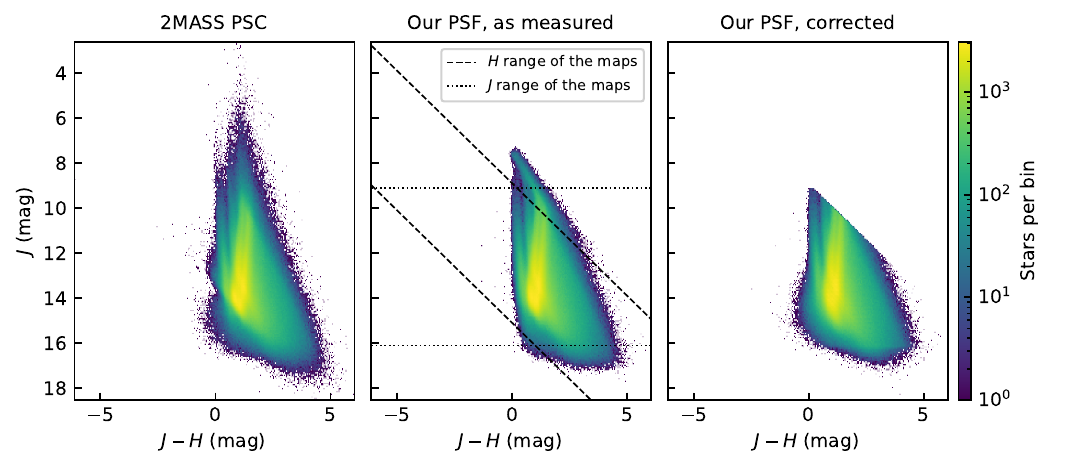}
\caption{$J$ against $J-H$ for the 3,547,769 catalog stars that our pipeline detected in both $J$ and $H$: the 2MASS Point Source Catalog magnitudes (left), our PSF magnitudes as measured (middle), and our PSF magnitudes after the per-cell correction, for the 3,430,199 stars with a bias value in both bands (right). The dashed and dotted lines in the middle panel bound the $H$ and $J$ magnitude ranges of the maps. Every star is counted in 0.04 by 0.06\,mag bins.\label{fig:cmd}}
\end{figure*}

As an illustration, we apply this correction to our own PSF photometry of real catalog stars (Figure~\ref{fig:cmd}). The sample is the 3,547,769 catalog stars that our pipeline detected at the catalog position in both $J$ and $H$. Each star is used once, from the image on which it lies nearest the frame center. The correction applies to 3,430,199 of these stars. The other 117,570 stars have no bias value in $J$ or $H$ at their measured magnitude. For these stars, either the measured magnitude lies outside the injected range, or their cell has no bias value at that magnitude bin. We describe the size of the correction by its median --- that is, the median bias subtracted. For stars with $J$ between 12 and 13, the median correction is $-$0.043\,mag in $J$, $-$0.032 in $H$, and $-$0.011 in $J-H$. For $J$ between 13 and 14, it is $-$0.084, $-$0.068, and $-$0.016, respectively. For $J$ between 14 and 15, it is $-$0.134, $-$0.111, and $-$0.027. $J$ and $H$ are biased in the same direction by similar amounts, so the two biases largely cancel in the $J-H$ color. As a result, the correction to $J-H$ is only 0.20--0.27 of the correction to $J$. The true magnitudes of the real stars on these images are not known independently. The corrected photometry of real stars therefore cannot itself be used to test the correction.

This correction evaluates the bias at the measured rather than the true magnitude. The bias in the maps is a function of the true magnitude, but the correction can evaluate it only at the measured magnitude, which is brighter. Where the bias is small, the measured and true magnitudes differ little, and the bias evaluated at either is nearly the same. Where the bias changes rapidly with magnitude, the correction removes only a fraction of it. On the crowded $J$ image of Section~\ref{sec:neighbor}, a star injected at $J = 14.4$~mag is measured, in the median, at $J = 12.68$~mag, 1.72\,mag too bright. Its bias read at the measured magnitude is only $-$0.10\,mag, so the corrected star remains about 1.6\,mag too bright. Over all 280,000 synthetic stars recovered on this image, each corrected with a table built from the other half of the stars as described below, and taking the median over 100 random splits into halves, the median residual (corrected minus injected magnitude) is within 0.02\,mag of zero at every injected magnitude bin from $J = 9.2$ to 13.0~mag. It is $-$0.06\,mag at $J = 13.2$~mag and $-$0.20\,mag at $J = 13.4$~mag. At $J = 14.4$ and 14.6~mag, it is $-$1.60 and $-$1.88\,mag, compared with biases of $-$1.716 and $-$1.985\,mag before the correction. On this image, stars injected at $J = 14.4$ and 14.6~mag therefore remain 1.60 and 1.88\,mag too bright after the correction.

We test this correction on synthetic stars, whose true magnitudes are known, using stars that were not used to build it. For every magnitude-range run and every image with a per-star table, we split the recovered synthetic stars at random into two halves. From the first half, we build a correction table that holds, for each cell and injected magnitude bin with at least five stars, the median of measured minus injected magnitude. We apply this table, without inversion, to each star of the second half at its measured magnitude, and define the residual as its corrected minus its injected magnitude. A star whose measured magnitude lies more than 0.1\,mag outside the range of bin centers in its cell's table gets no correction and is left out of the residual. The median over images of each image's median residual is within 0.04\,mag of zero at every magnitude bin from $J = 9.2$ to 14.4~mag except $J = 13.2$~mag, from $H = 9.0$ to 12.8~mag, and from $K_s = 8.4$ to 12.2~mag.

\section{Discussion}\label{sec:discussion}

\subsection{Comparison with earlier artificial-star results in the inner Galaxy}\label{sec:earlier}
Earlier artificial-star tests in the inner Galaxy used other wavelengths, resolutions, and recovery rules, so only some of their results can be compared with ours. ISOGAL surveyed the inner Galaxy at 7 and 15\,$\mu$m with ISOCAM on the Infrared Space Observatory. ISOGAL ran artificial-star tests on its images and reported both the sign and the size of the bias: ``The output magnitudes were found brighter than the input ones. This bias is very small for bright stars, but can reach 0.3 magnitude for the faintest ones in the densest fields, where the probability of blending with real stars is higher'' (\citealt{Schuller2003}, Section 3.4). ISOCAM observed at much longer wavelengths than ours, with $6''$ pixels ($3''$ for some fields). For scale only, we give the magnitude bins at which our footprint median, the median bias over all cells of all images, first exceeds 0.3\,mag in size. These magnitude bins are $J = 14.6$~mag ($-$0.372\,mag), $H = 13.6$~mag ($-$0.422), and $K_s = 13.0$~mag ($-$0.360). ISOGAL also set the limiting magnitude of each observation at the magnitude of 50\% completeness. Suppose we set our limit in the same way, at the magnitude bin where the median completeness falls below 1/2.
The stars kept at that limit would still be measured 0.15--0.22\,mag too bright in the footprint median (Section~\ref{sec:completeness}). A cut on completeness alone therefore does not remove the bias for the stars photometered here.

VVV ran artificial-star tests on every image for its photometric catalogs \citep{Surot2019}. The synthetic stars were placed on a hexagonal grid with 30 pixels between nodes, about twice the PSF radius. This spacing was chosen to avoid increasing the crowding artificially (see also \citealt{Zoccali2003}). A star was counted as recovered if its recovered magnitude was within 0.75\,mag of the injected one. The VVV tests produce two quantities. One is a completeness in each color--magnitude bin. The other is the dispersion of injected minus recovered magnitude, fitted with a fourth-degree polynomial in magnitude. The VVV measurement and ours differ mainly in this 0.75\,mag recovery criterion. Under the VVV criterion, a synthetic star measured more than 0.75\,mag too bright is counted as lost. The blends that produce the bias therefore 
decrease the completeness instead of entering the bias. Our rule sets no limit on the magnitude difference. Under our rule, the same star is counted as recovered, and its offset enters the median. The difference matters at the faint end of our maps. Our footprint median first exceeds 0.75\,mag in size at $J = 15.0$~mag, $H = 14.0$~mag, and $K_s = 13.4$~mag. On the crowded image of Section~\ref{sec:neighbor}, some synthetic stars at $J = 14.6$~mag were recovered on a detection that was already present before they were injected. These stars are measured about 2.5\,mag too bright. Neither choice is wrong. The VVV rule describes the stars measured close to their injected magnitude, while ours includes the blends. The two kinds of product are therefore not interchangeable.

For 2MASS itself, the Explanatory Supplement analyzed the survey's performance in the Galactic plane \citep{Carpenter2003}. That analysis estimated completeness from star counts in 0.2\,mag bins on $10'\times10'$ pixels. It took the magnitude at which the counts peak as the completeness limit. It also found a color bias in $H-K_s$ introduced by the PSF photometry, with a root-mean-square of 0.022\,mag at $|b| > 1^\circ$ before correction. It applied a first-order correction for this color bias. Our maps provide the crowding-induced magnitude bias that it did not map, for one pipeline over 54.33\,deg$^{2}$, in all three bands.

\begin{figure*}
\centering
\includegraphics[width=\textwidth]{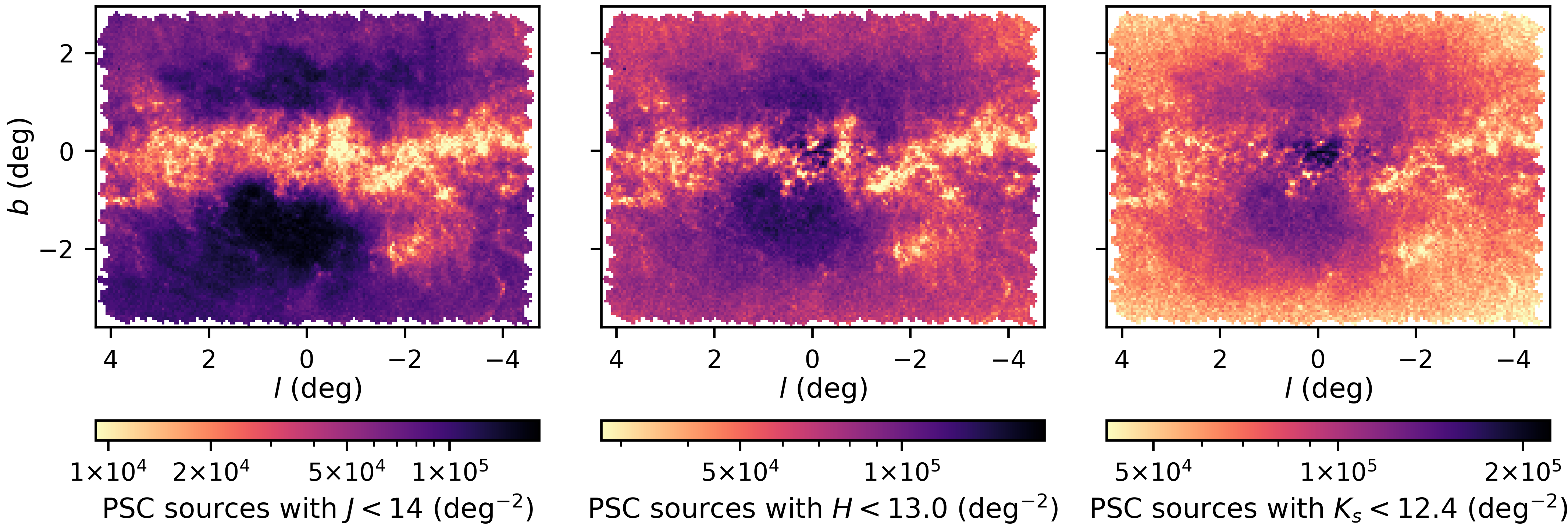}
\caption{Surface density of 2MASS Point Source Catalog sources with $J < 14$~mag (left), $H < 13.0$~mag (middle), and $K_s < 12.4$~mag (right) over the 1,735 Atlas Images, counted in 0.05\,deg pixels in Galactic coordinates. Sources in the overlap of two images are counted once, and only pixels whose center lies inside an image outline are shown. Each panel has its own logarithmic color scale, with darker colors for higher density.\label{fig:density}}
\end{figure*}

\subsection{Implications for the PRIME fields}\label{sec:prime}
Any use of 2MASS stars in the PRIME fields first meets one question, whether for calibration, star counts, or comparison. How faint can one go before the crowding bias exceeds a given size? Table~\ref{tab:strips} (Section~\ref{sec:strips}) answers this question in compact form. Because the magnitude at which the bias passes a given size changes with latitude, calibration stars are better selected with field-dependent magnitude limits than with one limit for all fields. For a survey that saturates near $H = 11$~mag, the stars usable for calibration at the $-0.05$~mag level then span only 0.6 to 1.4~mag in $H$, narrowest in the 1--2$^\circ$ strip. For each strip of Galactic latitude, the table gives the first magnitude bin at which the median bias of the strip passes each of three thresholds.

Table~\ref{tab:strips} does not describe PRIME's own photometry. PRIME has its own images, pipeline, saturation, and depth. Where PRIME magnitudes are compared with 2MASS stars in these fields, the table describes only the 2MASS side of the comparison. Even that holds only if those stars are measured as we measure them. For those 2MASS stars, the table gives the magnitude brighter than which the median bias over the strip is smaller than the stated amount. For a Mira variable star, a PRIME mean magnitude and a single-epoch 2MASS magnitude also differ by an amount set by the pulsation phase at the 2MASS epoch, independently of crowding (Section~\ref{sec:miradistances}).

Because crowding reduces the observed pulsation amplitude of a Mira (Section~\ref{sec:miradistances}), a search that keeps only long-period variables above an amplitude threshold may miss some in the most crowded fields.

\subsection{Bias and stellar density}\label{sec:density}
Crowding bias should grow with the number of neighbors that fall within the PSF of each star. Figure~\ref{fig:density} shows the surface density of 2MASS Point Source Catalog sources with $J < 14$~mag, $H < 13.0$~mag, and $K_s < 12.4$~mag over the footprint, counted from the catalog itself in 0.05\,deg pixels. Inside the footprint, the $J < 14$~mag density has a median of 68,800\,deg$^{-2}$ and ranges from 2,000 to 182,800\,deg$^{-2}$. The $J$ density map has the same structure as the $J$ and $H$ bias maps of Figure~\ref{fig:maps}: two dense lobes south and north of the Galactic plane, separated by a band of low counts along the plane, which we attribute to extinction.

\begin{figure*}
\centering
\includegraphics[width=\textwidth]{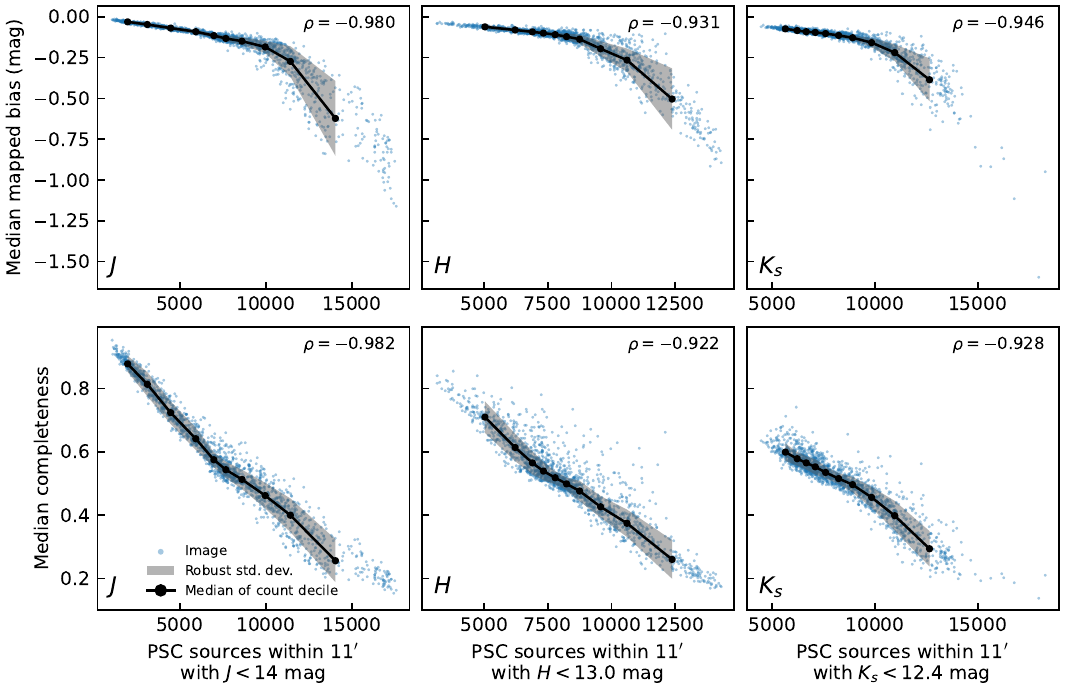}
\caption{Median mapped bias {\it (top)} and median completeness {\it (bottom)} of each of the 1,735 images per band, at the injection bins $J = 14.0$~mag {\it (left)}, $H = 13.0$~mag {\it (middle)}, and $K_s = 12.4$~mag {\it (right)}, against the number of 2MASS Point Source Catalog sources within $11'$ of the image center brighter than the same magnitude. Each point is one image. The black line joins the medians of the ten groups of images sorted by count, and the gray band spans each group median plus or minus its robust standard deviation (1.4826 times the median absolute deviation). Each panel gives the Spearman rank correlation $\rho$. The panels in a row share one vertical scale.\label{fig:densitycorr}}
\end{figure*}

To quantify this agreement, we compare, for each of the 1,735 images, the median mapped bias over its 100 cells with the number of catalog sources within $11'$ of the image center that are brighter than a limit in the same band: $J < 14$~mag, $H < 13.0$~mag, or $K_s < 12.4$~mag. Each limit is the magnitude bin where the footprint median bias first passes $-0.10$\,mag in that band. At these bins, the Spearman rank correlation is $\rho = -0.980$ in $J$, $-0.931$ in $H$, and $-0.946$ in $K_s$ (Figure~\ref{fig:densitycorr}, top). In $J$, the median mapped bias is $-0.042$\,mag in the quarter of the images with the lowest counts and $-0.338$\,mag in the quarter with the highest.

The completeness follows the counts as closely as the bias does (Figure~\ref{fig:densitycorr}, bottom). At the same magnitude bins, the Spearman rank correlation between the median completeness of each image and its counts is $\rho = -0.982$ in $J$, $-0.922$ in $H$, and $-0.928$ in $K_s$. Such counts could therefore be used to estimate the bias and completeness in fields we did not test, but only up to moderate densities. We sort the images into ten equal groups by their counts. In each of the eight lowest groups, the median bias of an image has a robust standard deviation of at most 0.046\,mag about the group median. In the densest group, it is 0.229\,mag in $J$, 0.188\,mag in $H$, and 0.131\,mag in $K_s$. The counts come from the 2MASS catalog, which is itself incomplete in the densest fields, so they may understate the stellar density where the bias is largest.

The close agreement in $J$ shows that the mapped bias follows the local density of the stars that the images record, as expected if blending with neighbors produces it. Counted with the $J < 14$~mag sources instead, the $K_s$ correlation falls to $\rho = -0.350$. In the plane, extinction suppresses the $J < 14$~mag counts, while the $K_s$ images still record many faint stars, and there the $K_s$ bias is as large as elsewhere: the median mapped bias at $K_s = 12.4$~mag is $-0.110$\,mag for the images centered at $|b| < 0.5^\circ$ and $-0.107$\,mag for the others.

The latitude strips of Section~\ref{sec:strips} differ between bands. The strip on the Galactic plane is the least biased in $J$ and $H$, but not in $K_s$. We interpret this band difference as an effect of extinction by dust. In this interpretation, dust in the plane removes the faint stars that would otherwise blend with the measured stars, and this lowers the bias there. Inside the planned JASMINE Galactic Center Survey area (Figure~\ref{fig:footprint}; \citealt{Kawata2024}), the median mapped $J$ bias at $J = 14.6$~mag is $-0.05$~mag, against $-0.37$~mag over the whole footprint, and 95\% of the cells there lie above $-0.14$~mag. Extinction is weaker at longer wavelengths. Toward the Galactic center, the extinctions in the 2MASS $J$, $H$, and $K_s$ bands are in the proportion $A_J : A_H : A_{K_s} = 2.86 : 1.60 : 1$ \citep{Nishiyama2009}. $J$ is thus dimmed about 2.9 times as much as $K_s$, and the effect should be weakest in $K_s$. We have not measured the extinction in this work, so this explanation remains an interpretation.

\subsection{Analyses sensitive to the bias and the incompleteness}\label{sec:sensitive}
Our maps do not show that earlier conclusions based on 2MASS are affected, but they identify kinds of analyses that are sensitive to the bias and the incompleteness. We discuss three here; Section~\ref{sec:miradistances} treats Mira-based distances.

The red clump (RC) is the main tracer of the three-dimensional structure of the bulge \citep[e.g.,][]{McWilliam2010,Saito2011,Wegg2013}. With the RC absolute magnitude $M_{K_s,{\rm RC}} = -1.72$~mag that \citet{Wegg2013} adopted for VVV fields at $|b| \gtrsim 1^\circ$ and the Galactic center distance modulus of 14.58~mag \citep{Matsunaga2009}, an RC star at the Galactic center has $K_{s0} \approx 12.9$~mag. Because the bar is inclined by $27^\circ$ to the line of sight \citep{Wegg2013}, with its near side at positive longitudes \citep{McWilliam2010}, the sight lines of our footprint cross its major axis between $K_{s0} \approx 12.6$~mag at $l = +4.0^\circ$ and $13.2$~mag at $l = -4.4^\circ$, and the RC has an intrinsic width of 0.18~mag \citep{Wegg2013}. Before extinction, the typical RC star in our footprint therefore lies near the magnitudes where the footprint median $K_s$ bias passes $-0.10$~mag ($K_s = 12.4$~mag) and $-0.20$~mag ($K_s = 12.8$~mag), and extinction moves it fainter, where the bias is larger. A bias of this size that varies across the sky would shift and broaden the RC peak in the luminosity function, and incompleteness would change the numbers of stars on either side of it. Both could alter the inferred density along each line of sight, the bar orientation, the X-shaped morphology, and the relative numbers and magnitude separation of the near and far RC populations. Earlier studies limited or corrected for the incompleteness near the RC: \citet{McWilliam2010} noted that at $b = -4^\circ$ the completeness of the 2MASS catalog drops abruptly below the RC,  \citet{Saito2011} excluded $|b| < 3.5^\circ$ for this reason, \citet{Wegg2013} corrected VVV star counts with artificial-star tests, and \citet{Portail2017} included the 2MASS incompleteness in the ARGOS selection function. We are not aware of a study that quantifies the effect of the magnitude bias itself on the inferred bulge morphology.

Extinction maps and extinction laws from NIR colors \citep[e.g.,][]{Dutra2003,Marshall2006,Stead2009,Gonzalez2012,MaizApellaniz2020} depend on the difference between the biases in two bands. For a red giant with $K_s = 11.0$~mag and $J - K_s = 3.0$~mag, the footprint medians are $-0.042$~mag in $K_s$ and $-0.114$~mag in $J$ (Table~\ref{tab:bias}); thus, from these tabulated values, its $J - K_s$ would be 0.072~mag too blue and, with $A_J/A_{K_s} = 2.86$ \citep{Nishiyama2009}, its $A_{K_s}$ underestimated by 0.039~mag. Because the bias varies across the sky, this error would also vary, and could appear as a spatial variation of the extinction law. Incompleteness that is stronger in $J$ could further remove the most reddened stars and lead to an underestimate of the extinction. \citet{Dutra2003} found their fit unaffected by the $J$-band detection limit where $A_K \lesssim 1.5$~mag and crowding does not substantially increase the photometric uncertainties, and they restricted the fit to $K_s \le 11.0$~mag in the crowded, high-extinction areas near the plane. Through the calibration of VVV against 2MASS \citep{Hajdu2020}, these biases can also enter VVV-based extinction studies.

Photometric metallicities from the colors, magnitudes, and slopes of the red giant branch \citep[RGB; e.g.,][]{Zoccali2003,Valenti2004,Gonzalez2011,Gonzalez2013,Cohen2017} also depend on the difference between the biases in two bands. With the calibration $(J-K)_0 = 0.21\,[{\rm M/H}] + 1.04$ at $M_K = -5$ mag \citep{Valenti2004}, a color error $\Delta(J-K_s)$ changes the inferred metallicity by $\Delta(J-K_s)/0.21$. For an upper-RGB star at $K_s = 11.0$~mag and $J = 13.0$~mag, the footprint medians are $-0.042$ and $-0.054$~mag (Table~\ref{tab:bias}); so, from these tabulated values, its $J - K_s$ would be 0.012~mag too blue and its metallicity 0.06~dex too low. The median effect is small for these bright stars, but the bias varies from cell to cell and grows quickly at fainter magnitudes, and incompleteness that depends on color could change the shape of the metallicity distribution function. Because crowding changes strongly with Galactic latitude, these effects could also create or alter an apparent metallicity gradient. \citet{Gonzalez2013} replaced the VVV stars brighter than $K_s = 12$~mag, which are saturated, with 2MASS photometry, calibrated VVV to 2MASS with stars at $12 < K_s < 13$~mag, where our footprint median $K_s$ bias passes $-0.10$~mag (at $K_s = 12.4$~mag), and restricted their analysis to $|b| > 2^\circ$ because 2MASS is severely affected by crowding near the Galactic plane.

\subsection{Implications for Mira-based distance and extinction estimates}\label{sec:miradistances}
The NIR PLRs of oxygen-rich Mira variables provide a means of determining distances in the regions of high extinction of the Galactic bulge \citep{Whitelock2008,Matsunaga2009}. The extended atmospheres of AGB stars are intrinsically dynamic, with convection interacting with self-excited pulsations \citep{Ahmad2023,Ahmad2025}, while atmospheric asymmetries and inhomogeneous circumstellar dust distributions can further influence their observable properties \citep{Wiegert2024}. Surface brightness inhomogeneities and associated photocenter displacements can contribute to astrometric uncertainties \citep{Beguin2024}, and reliable parallax-based distances for individual AGB stars remain challenging to obtain \citep{Andriantsaralaza2022}. These uncertainties are relevant to the calibration of Mira PLRs, both through the determination of stellar magnitudes and uncertainties in calculating distances. Here we consider a separate observational systematic: the propagation of photometric crowding biases into PLR-based distances and extinction estimates.

Whether a Mira reaches these biases depends on its period, its extinction, and its pulsation phase. With the PLRs and the Galactic center distance modulus of 14.58~mag of \citet{Matsunaga2009}, bulge Miras with periods of 100--350~d have mean magnitudes $J_0 = 8.1$--9.6, $H_0 = 7.3$--9.0, and $K_{s0} = 6.8$--8.8~mag. Without extinction, the footprint median bias at the brightest magnitudes we tested is at most 0.010~mag in size. With $A_J : A_H : A_{K_s} = 2.86 : 1.60 : 1$ \citep{Nishiyama2009}, the footprint median passes $-0.10$~mag in $J$ once $A_{K_s} \gtrsim 1.5$~mag for $P = 100$~d and 2.1~mag for $P = 350$~d, in $H$ once $A_{K_s} \gtrsim 2.5$ and 3.6~mag, and in $K_s$ once $A_{K_s} \gtrsim 3.6$ and 5.6~mag. Toward the Galactic center, \citet{Matsunaga2009} found $A_{K_s}$ from 1.5 to more than 4~mag. Miras in the most extinguished fields can therefore reach this regime in $J$ and $H$ over the whole period range, and short-period Miras also in $K_s$, while Miras in fields with $A_{K_s} \lesssim 1.5$~mag remain brighter than it in all three bands. The bias also grows toward minimum light, as discussed below.

\begin{figure}[t]
    \includegraphics[width=\columnwidth]{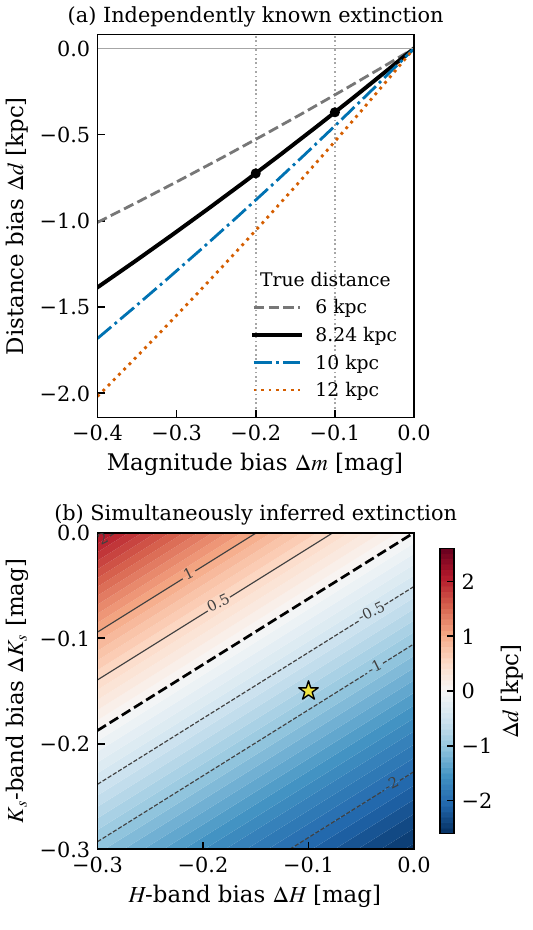}
    \caption{Illustrative propagation of magnitude biases into
    Mira-based distances. (a) Distance bias as a function of
    magnitude bias for four true distances, assuming independently
    known extinction. Dotted lines mark biases of $-0.10$ and
    $-0.20$~mag; circles mark the corresponding offsets at 8.24~kpc.
    (b) Distance bias for simultaneous distance and extinction
    estimates from $H$ and $K_s$, adopting $d_{\mathrm{true}}=8.24$~kpc
    and $A_H/A_{K_s}=1.60$. Contours are labeled in kpc, the thick dashed
    contour marks zero distance bias, thin dashed contours mark negative
    values, and the star denotes the example in the text. The magnitude offsets in both panels are prescribed
    rather than measured for individual Miras.}
    \label{fig:mira_distance_bias}
\end{figure}

For a fixed PLR, pulsation period, and extinction, a bias $\Delta m$ (measured minus true) translates directly into a distance modulus bias $\Delta\mu = \Delta m$, yielding a fractional distance bias of $\Delta d/d_{\mathrm{true}}=10^{\Delta\mu/5}-1$. The footprint median bias in our maps first passes $-0.10$~mag at $J=14.0$, $H=13.0$, and $K_s=12.4$~mag, and $-0.20$~mag at $J=14.4$, $H=13.4$, and $K_s=12.8$~mag. For a representative distance of 8.24~kpc \citep{Matsunaga2009}, biases of $-0.10$ and $-0.20$~mag in the adopted mean magnitude would underestimate the distance by 4.5\% and 8.8\%, corresponding to 0.37 and 0.73~kpc, respectively (Figure~\ref{fig:mira_distance_bias}a). For comparison, \citet{Matsunaga2009} estimated a random uncertainty of about 0.2~mag in the distance modulus of an individual Mira and a systematic uncertainty of 0.11~mag in their determination of the Galactic center distance modulus. The photometric biases considered here are thus comparable in scale to these uncertainties, although they represent a different source of error and need not average out in a sample of stars.

When extinction and distance are inferred simultaneously from multiband photometry \citep[e.g.,][]{Matsunaga2009}, a differential bias between bands also affects the inferred extinction. Eliminating the distance modulus $\mu = m_\lambda - M_\lambda(P) - A_\lambda$ (for mean apparent magnitude $m_\lambda$, PLR absolute magnitude $M_\lambda(P)$ at period $P$, and extinction $A_\lambda$) between two bands $i$ and $j$ with $r_i = A_i/A_{K_s}$ and $r_j = A_j/A_{K_s}$ gives
\begin{equation}
    A_{K_s}=\frac{(m_i-m_j)-[M_i(P)-M_j(P)]}{r_i-r_j}.
    \label{eq:mira_extinction}
\end{equation}
For fixed extinction ratios and PLRs, the biases in extinction and
distance modulus are therefore
\begin{align}
    \Delta A_{K_s} &= \frac{\Delta m_i-\Delta m_j}{r_i-r_j},
    \label{eq:mira_extinction_bias}\\
    \Delta\mu
        &= \Delta m_j-r_j\Delta A_{K_s} \nonumber\\
        &= \frac{r_i\Delta m_j-r_j\Delta m_i}{r_i-r_j}.
    \label{eq:mira_multiband_distance_bias}
\end{align}
Adopting $A_J:A_H:A_{K_s}=2.86:1.60:1$ for the 2MASS system \citep{Nishiyama2009}, consider the $H$ and $K_s$ bands as an example. If $\Delta H=-0.10$~mag and $\Delta K_s=-0.15$~mag, the inferred $A_{K_s}$ is overestimated by 0.083~mag and $\mu$ is underestimated by 0.233~mag, giving a distance underestimate of 10.2\% (0.84~kpc at 8.24~kpc). As Figure~\ref{fig:mira_distance_bias}b illustrates, the extinction bias may either amplify or partially compensate for the distance bias from $K_s$ alone. In fact, even negative biases in both bands can yield an overestimated distance if the extinction is sufficiently underestimated. For the adopted extinction law, estimates of $A_{K_s}$ from $H-K_s$ are particularly sensitive to differential magnitude biases owing to the relatively small difference between the extinction coefficients of the two bands. The relatively small median changes in $J-H$ obtained when applying our corrections to real stars do not necessarily imply small color errors for individual sources, which depend on the joint distribution of the photometric uncertainties in the two bands.

Single-epoch 2MASS photometry also samples a Mira at a particular pulsation phase rather than measuring its cycle-averaged magnitude, adding scatter to the PLR \citep{Uttenthaler2026}. This variability-induced scatter is distinct from the systematic magnitude offsets associated with crowding. If a neighbor contributes constant unresolved flux, its fractional contribution increases toward minimum light, producing a phase-dependent magnitude bias and reducing the observed amplitude. Multiepoch photometry can mitigate uncertainties due to phase sampling, but averaging alone does not remove the systematic contribution of blended flux.

Spatial variations in these biases could distort the inferred line-of-sight distribution of Miras and the extinction toward them, with implications for studies of the bulge, bar, and nuclear stellar disk \citep[e.g.,][]{Matsunaga2009,Catchpole2016,Sanders2022}. The calculations above illustrate the consequences of magnitude biases of the sizes found in this work; they do not establish the bias of Mira mean magnitudes, individual distances, or the joint photometric uncertainties across bands. Moreover, at fainter magnitudes, the mapped biases can include source confusion and selection effects associated with our recovery criterion, rather than solely the additional flux from unresolved neighbors. Nor do our maps directly characterize the 2MASS Point Source Catalog or PRIME photometry. A quantitative assessment for PRIME would require artificial-star tests with its own images and photometric pipeline, ideally accounting for variability and multiband recovery, in preparation for studies with JASMINE.

\subsection{Caveats}\label{sec:limitations}
The maps measure the bias of one pipeline, SExtractor and PSFEx run as described in Section~\ref{sec:pipeline}, on the 2MASS Atlas Images. SExtractor detects and measures the sources, and PSFEx builds the PSF model that SExtractor fits for a PSF magnitude. The 2MASS Point Source Catalog was instead produced by the survey's own profile-fit pipeline, which we cannot rerun. The maps therefore do not measure the bias of the catalog magnitudes. We did compare the two pipelines, on the unflagged stars with catalog photometric quality flag A that both measured (Section~\ref{sec:pscresult}). After a per-image offset is removed, the two pipelines agree to within 0.009\,mag in every 0.5\,mag bin. This agreement bounds only how differently the two pipelines treat those unflagged stars.

The PSF model is constant across each image (Section~\ref{sec:pipeline}). If the true PSF varies across an image, that variation enters the measured magnitudes of real neighbors, and therefore the bias. We have not measured the size of this effect. The blank-frame reference uses the same constant model, so subtracting it does not remove this effect.

The recovery rule of Section~\ref{sec:recovery} sets no limit on the difference between the measured and injected magnitudes. Section~\ref{sec:neighbor} shows the consequence on a crowded image. There, at the faint end, the rule increasingly assigns the detection of a brighter real neighbor to the synthetic star. Users can apply other rules from the per-star tables (Section~\ref{sec:products}), such as the VVV criterion on the magnitude difference.

\section{Data release}\label{sec:release}

For this study, we provide both the bias maps and the corresponding stellar catalogs. We will release the per-image products for all three bands. These products are the arrays of Section~\ref{sec:products}, together with the standard error of each cell's median bias. Several further items will be released with them. These are the field list, the stitched maps, and the latitude-strip medians and percentiles of Section~\ref{sec:strips}. The per-star tables of synthetic stars used in Sections~\ref{sec:neighbor}, \ref{sec:positive}, and \ref{sec:intended} will also be released. All of these will be made available upon publication at \url{https://github.com/siyangliastro/2mass-prime-bulge-crowding-bias-maps}.

\section{Summary}\label{sec:summary}
We used artificial-star tests to measure the photometric bias and completeness of a reproducible PSF photometry pipeline, SExtractor with PSFEx. The pipeline was applied to the 2MASS Atlas Images in $J$, $H$, and $K_s$ that cover the 35 primary Galactic-bulge fields of PRIME. These are 1,735 images per band, covering 54.33\,deg$^{2}$. We divided each image into 100 cells and  injected synthetic stars at every 0.2\,mag. The injected range starts at the saturation limit of the 2MASS photometry ($J = 9.2$~mag, $H = 9.0$~mag, $K_s = 8.4$~mag) and ends at the depth of the shallowest image ($J = 16.0$~mag, $H = 15.0$~mag, $K_s = 14.4$~mag). We continued injecting until 100 synthetic stars were recovered in every cell and magnitude bin, or until 2,000 had been injected into it. In total, we injected 3,464,808,385 synthetic stars and recovered 1,557,944,200.

Our PSF photometry of real stars agrees with the 2MASS Point Source Catalog to within 0.009\,mag in every 0.5\,mag bin, after we remove a constant offset for each image. The median of this per-image offset is +0.025 ($J$), +0.009 ($H$), and +0.020 ($K_s$)\,mag.

Stars are measured too bright in almost every cell, and the bias grows with magnitude. The footprint median, the median bias over all cells, passes $-$0.10\,mag at $J = 14.0$~mag, $H = 13.0$~mag, and $K_s = 12.4$~mag. It passes $-$0.20\,mag at $J = 14.4$~mag, $H = 13.4$~mag, and $K_s = 12.8$~mag. The bias varies strongly across the sky. In $J$ and $H$, it is concentrated in two lobes, south and north of the Galactic plane. In $K_s$, the inner plane is as biased as the lobes. Consider a single correction for the whole footprint, at the magnitudes where the footprint median passes $-$0.10\,mag. Because of this variation, such a correction would be incorrect by 0.2\,mag or more for 10--15\% of the cells. Corrections must therefore be applied per cell. Completeness under our recovery rule falls below 1/2
at $J = 14.4$~mag, $H = 13.2$~mag, and $K_s = 12.6$~mag. At these magnitudes, the recovered stars are already measured 0.15--0.22\,mag too bright in the footprint median.

We tested a per-cell correction on held-out synthetic stars, that is, synthetic stars not used to build it. The correction reduces the median magnitude residual to within 0.04\,mag down to $J = 14.4$~mag (except at $J = 13.2$~mag), $H = 12.8$~mag, and $K_s = 12.2$~mag. Fainter than these limits, the correction fails. On a crowded image, we trace the failure to the recovery rule. At faint magnitudes, the rule increasingly assigns the detection of a brighter real neighbor to the synthetic star.

The maps are released together with per-image products. Together, they show where, and down to what magnitude, 2MASS photometry toward the bulge can be used before crowding bias exceeds a given size. While these maps cannot be used to directly apply bias corrections for other catalogs, they can provide indications of the relative sizes of crowding biases across spatial position and magnitude for similar photometric datasets and analyses of the Galactic bulge.

\begin{ack}
S.L. acknowledges support for a postdoctoral fellowship from the Brinson Foundation.
A.V.F.’s research group at U.C. Berkeley is supported by
numerous donors.
A.A. and N.M. acknowledge  support from NAOJ JASMINE Scientific Research Grant Code 2024-01.
Claude (Anthropic) was used to assist with data analysis, verification, and manuscript preparation.
\end{ack}

\paragraph{Software}
Source Extractor \citep{Bertin1996}, PSFEx \citep{Bertin2011}, STDPipe \citep{Karpov2021}.

\clearpage
\onecolumn
\footnotesize\setlength{\tabcolsep}{3pt}
\begin{longtable}{rrrrrrrrrrrrr}
\caption{Footprint-wide bias and completeness per band and injection magnitude bin\label{tab:bias}}\\
\hline\hline
Bin & Images & Cells & Median & SE & $p_{16}$ & $p_{84}$ & $f_{<-0.05}$ & $f_{<-0.10}$ & $f_{<-0.20}$ & $f_{<-0.50}$ & Compl. & $\sigma_{\rm cell}$ \\
\hline
\endfirsthead
\hline\hline
Bin & Images & Cells & Median & SE & $p_{16}$ & $p_{84}$ & $f_{<-0.05}$ & $f_{<-0.10}$ & $f_{<-0.20}$ & $f_{<-0.50}$ & Compl. & $\sigma_{\rm cell}$ \\
\hline
\endhead
\hline
\endfoot
\hline
\multicolumn{13}{c}{$J$} \\
\hline
9.2 & 1,735 & 173,500 & $-$0.004 & $<$0.0001 & $-$0.006 & $-$0.002 & 0.000 & 0.000 & 0.000 & 0.000 & 1.000 & 0.0008 \\
9.4 & 1,735 & 173,500 & $-$0.005 & $<$0.0001 & $-$0.007 & $-$0.003 & 0.000 & 0.000 & 0.000 & 0.000 & 1.000 & 0.0009 \\
9.6 & 1,735 & 173,500 & $-$0.005 & $<$0.0001 & $-$0.008 & $-$0.003 & 0.000 & 0.000 & 0.000 & 0.000 & 1.000 & 0.0010 \\
9.8 & 1,735 & 173,500 & $-$0.006 & 0.0001 & $-$0.010 & $-$0.003 & 0.000 & 0.000 & 0.000 & 0.000 & 1.000 & 0.0012 \\
10.0 & 1,735 & 173,500 & $-$0.007 & 0.0001 & $-$0.011 & $-$0.004 & 0.000 & 0.000 & 0.000 & 0.000 & 1.000 & 0.0014 \\
10.2 & 1,735 & 173,500 & $-$0.008 & 0.0001 & $-$0.013 & $-$0.004 & 0.000 & 0.000 & 0.000 & 0.000 & 0.990 & 0.0016 \\
10.4 & 1,735 & 173,500 & $-$0.009 & 0.0001 & $-$0.015 & $-$0.005 & 0.000 & 0.000 & 0.000 & 0.000 & 0.990 & 0.0019 \\
10.6 & 1,735 & 173,500 & $-$0.011 & 0.0001 & $-$0.017 & $-$0.006 & 0.000 & 0.000 & 0.000 & 0.000 & 0.990 & 0.0022 \\
10.8 & 1,735 & 173,500 & $-$0.012 & 0.0001 & $-$0.020 & $-$0.006 & 0.000 & 0.000 & 0.000 & 0.000 & 0.980 & 0.0025 \\
11.0 & 1,735 & 173,500 & $-$0.014 & 0.0002 & $-$0.023 & $-$0.007 & 0.001 & 0.000 & 0.000 & 0.000 & 0.971 & 0.0029 \\
11.2 & 1,735 & 173,500 & $-$0.017 & 0.0002 & $-$0.027 & $-$0.008 & 0.004 & 0.000 & 0.000 & 0.000 & 0.971 & 0.0034 \\
11.4 & 1,735 & 173,500 & $-$0.019 & 0.0002 & $-$0.031 & $-$0.009 & 0.014 & 0.000 & 0.000 & 0.000 & 0.962 & 0.0040 \\
11.6 & 1,735 & 173,500 & $-$0.022 & 0.0002 & $-$0.035 & $-$0.011 & 0.033 & 0.000 & 0.000 & 0.000 & 0.943 & 0.0046 \\
11.8 & 1,735 & 173,500 & $-$0.025 & 0.0003 & $-$0.040 & $-$0.012 & 0.067 & 0.000 & 0.000 & 0.000 & 0.935 & 0.0054 \\
12.0 & 1,735 & 173,500 & $-$0.028 & 0.0003 & $-$0.046 & $-$0.014 & 0.120 & 0.002 & 0.000 & 0.000 & 0.917 & 0.0063 \\
12.2 & 1,735 & 173,500 & $-$0.032 & 0.0004 & $-$0.053 & $-$0.016 & 0.194 & 0.006 & 0.000 & 0.000 & 0.901 & 0.0073 \\
12.4 & 1,735 & 173,500 & $-$0.037 & 0.0005 & $-$0.061 & $-$0.018 & 0.280 & 0.016 & 0.000 & 0.000 & 0.877 & 0.0086 \\
12.6 & 1,735 & 173,500 & $-$0.042 & 0.0005 & $-$0.070 & $-$0.020 & 0.372 & 0.037 & 0.000 & 0.000 & 0.847 & 0.0100 \\
12.8 & 1,735 & 173,500 & $-$0.047 & 0.0006 & $-$0.080 & $-$0.022 & 0.463 & 0.073 & 0.001 & 0.000 & 0.820 & 0.0118 \\
13.0 & 1,735 & 173,500 & $-$0.054 & 0.0007 & $-$0.093 & $-$0.025 & 0.544 & 0.128 & 0.004 & 0.000 & 0.794 & 0.0139 \\
13.2 & 1,735 & 173,500 & $-$0.061 & 0.0008 & $-$0.108 & $-$0.028 & 0.613 & 0.198 & 0.014 & 0.000 & 0.752 & 0.0164 \\
13.4 & 1,735 & 173,500 & $-$0.070 & 0.0009 & $-$0.128 & $-$0.031 & 0.672 & 0.285 & 0.041 & 0.001 & 0.714 & 0.0194 \\
13.6 & 1,735 & 173,500 & $-$0.081 & 0.0012 & $-$0.157 & $-$0.035 & 0.723 & 0.378 & 0.090 & 0.008 & 0.671 & 0.0231 \\
13.8 & 1,735 & 173,500 & $-$0.094 & 0.0015 & $-$0.203 & $-$0.039 & 0.764 & 0.469 & 0.164 & 0.034 & 0.625 & 0.0273 \\
14.0 & 1,735 & 173,500 & $-$0.114 & 0.0021 & $-$0.303 & $-$0.043 & 0.804 & 0.556 & 0.267 & 0.085 & 0.575 & 0.0326 \\
14.2 & 1,735 & 173,500 & $-$0.147 & 0.0042 & $-$0.506 & $-$0.049 & 0.837 & 0.637 & 0.395 & 0.163 & 0.515 & 0.0392 \\
14.4 & 1,735 & 173,500 & $-$0.216 & 0.0082 & $-$0.780 & $-$0.057 & 0.866 & 0.703 & 0.520 & 0.280 & 0.437 & 0.0476 \\
14.6 & 1,731 & 173,100 & $-$0.372 & 0.0172 & $-$1.065 & $-$0.066 & 0.888 & 0.753 & 0.616 & 0.426 & 0.340 & 0.0569 \\
14.8 & 1,688 & 168,800 & $-$0.597 & 0.0229 & $-$1.300 & $-$0.075 & 0.905 & 0.787 & 0.676 & 0.542 & 0.259 & 0.0644 \\
15.0 & 1,619 & 161,900 & $-$0.832 & 0.0224 & $-$1.506 & $-$0.085 & 0.918 & 0.813 & 0.716 & 0.614 & 0.204 & 0.0702 \\
15.2 & 1,477 & 147,700 & $-$1.006 & 0.0256 & $-$1.651 & $-$0.093 & 0.925 & 0.829 & 0.739 & 0.647 & 0.177 & 0.0739 \\
15.4 & 1,278 & 127,800 & $-$1.104 & 0.0323 & $-$1.759 & $-$0.099 & 0.930 & 0.838 & 0.750 & 0.657 & 0.164 & 0.0756 \\
15.6 & 999 & 99,900 & $-$1.020 & 0.0457 & $-$1.801 & $-$0.097 & 0.928 & 0.836 & 0.741 & 0.637 & 0.170 & 0.0746 \\
15.8 & 711 & 71,100 & $-$0.766 & 0.0461 & $-$1.710 & $-$0.091 & 0.921 & 0.824 & 0.715 & 0.585 & 0.204 & 0.0697 \\
16.0 & 532 & 53,200 & $-$0.668 & 0.0444 & $-$1.567 & $-$0.095 & 0.927 & 0.832 & 0.715 & 0.564 & 0.219 & 0.0678 \\
\hline
\multicolumn{13}{c}{$H$} \\
\hline
9.0 & 1,735 & 173,500 & $-$0.007 & $<$0.0001 & $-$0.011 & $-$0.005 & 0.000 & 0.000 & 0.000 & 0.000 & 0.990 & 0.0014 \\
9.2 & 1,735 & 173,500 & $-$0.008 & 0.0001 & $-$0.013 & $-$0.005 & 0.000 & 0.000 & 0.000 & 0.000 & 0.990 & 0.0017 \\
9.4 & 1,735 & 173,500 & $-$0.010 & 0.0001 & $-$0.015 & $-$0.006 & 0.000 & 0.000 & 0.000 & 0.000 & 0.980 & 0.0020 \\
9.6 & 1,735 & 173,500 & $-$0.011 & 0.0001 & $-$0.017 & $-$0.007 & 0.000 & 0.000 & 0.000 & 0.000 & 0.980 & 0.0023 \\
9.8 & 1,735 & 173,500 & $-$0.013 & 0.0001 & $-$0.020 & $-$0.008 & 0.000 & 0.000 & 0.000 & 0.000 & 0.971 & 0.0026 \\
10.0 & 1,735 & 173,500 & $-$0.015 & 0.0001 & $-$0.022 & $-$0.010 & 0.001 & 0.000 & 0.000 & 0.000 & 0.962 & 0.0031 \\
10.2 & 1,735 & 173,500 & $-$0.017 & 0.0001 & $-$0.026 & $-$0.011 & 0.002 & 0.000 & 0.000 & 0.000 & 0.943 & 0.0036 \\
10.4 & 1,735 & 173,500 & $-$0.020 & 0.0001 & $-$0.030 & $-$0.013 & 0.007 & 0.000 & 0.000 & 0.000 & 0.935 & 0.0042 \\
10.6 & 1,735 & 173,500 & $-$0.023 & 0.0001 & $-$0.034 & $-$0.014 & 0.020 & 0.000 & 0.000 & 0.000 & 0.917 & 0.0048 \\
10.8 & 1,735 & 173,500 & $-$0.026 & 0.0002 & $-$0.039 & $-$0.016 & 0.048 & 0.000 & 0.000 & 0.000 & 0.901 & 0.0056 \\
11.0 & 1,735 & 173,500 & $-$0.030 & 0.0002 & $-$0.044 & $-$0.019 & 0.095 & 0.000 & 0.000 & 0.000 & 0.885 & 0.0066 \\
11.2 & 1,735 & 173,500 & $-$0.034 & 0.0002 & $-$0.051 & $-$0.021 & 0.167 & 0.002 & 0.000 & 0.000 & 0.862 & 0.0076 \\
11.4 & 1,735 & 173,500 & $-$0.038 & 0.0002 & $-$0.058 & $-$0.024 & 0.261 & 0.008 & 0.000 & 0.000 & 0.833 & 0.0089 \\
11.6 & 1,735 & 173,500 & $-$0.043 & 0.0003 & $-$0.066 & $-$0.027 & 0.369 & 0.022 & 0.000 & 0.000 & 0.806 & 0.0105 \\
11.8 & 1,735 & 173,500 & $-$0.049 & 0.0003 & $-$0.076 & $-$0.030 & 0.481 & 0.050 & 0.000 & 0.000 & 0.775 & 0.0123 \\
12.0 & 1,735 & 173,500 & $-$0.056 & 0.0004 & $-$0.088 & $-$0.033 & 0.586 & 0.100 & 0.001 & 0.000 & 0.735 & 0.0145 \\
12.2 & 1,735 & 173,500 & $-$0.063 & 0.0005 & $-$0.102 & $-$0.037 & 0.678 & 0.171 & 0.006 & 0.000 & 0.699 & 0.0171 \\
12.4 & 1,735 & 173,500 & $-$0.072 & 0.0006 & $-$0.120 & $-$0.041 & 0.750 & 0.261 & 0.022 & 0.000 & 0.654 & 0.0203 \\
12.6 & 1,735 & 173,500 & $-$0.083 & 0.0007 & $-$0.145 & $-$0.046 & 0.807 & 0.372 & 0.063 & 0.002 & 0.610 & 0.0241 \\
12.8 & 1,735 & 173,500 & $-$0.098 & 0.0010 & $-$0.188 & $-$0.052 & 0.851 & 0.489 & 0.140 & 0.017 & 0.562 & 0.0286 \\
13.0 & 1,735 & 173,500 & $-$0.120 & 0.0015 & $-$0.283 & $-$0.059 & 0.887 & 0.603 & 0.258 & 0.064 & 0.510 & 0.0342 \\
13.2 & 1,735 & 173,500 & $-$0.158 & 0.0028 & $-$0.480 & $-$0.070 & 0.917 & 0.711 & 0.401 & 0.151 & 0.450 & 0.0413 \\
13.4 & 1,735 & 173,500 & $-$0.240 & 0.0064 & $-$0.754 & $-$0.088 & 0.943 & 0.805 & 0.563 & 0.279 & 0.376 & 0.0509 \\
13.6 & 1,732 & 173,200 & $-$0.422 & 0.0131 & $-$1.054 & $-$0.120 & 0.963 & 0.878 & 0.715 & 0.444 & 0.287 & 0.0624 \\
13.8 & 1,683 & 168,300 & $-$0.673 & 0.0147 & $-$1.303 & $-$0.183 & 0.975 & 0.925 & 0.825 & 0.616 & 0.216 & 0.0734 \\
14.0 & 1,594 & 159,400 & $-$0.933 & 0.0138 & $-$1.512 & $-$0.313 & 0.982 & 0.952 & 0.892 & 0.758 & 0.171 & 0.0824 \\
14.2 & 1,426 & 142,600 & $-$1.158 & 0.0118 & $-$1.662 & $-$0.506 & 0.987 & 0.967 & 0.929 & 0.842 & 0.144 & 0.0890 \\
14.4 & 1,186 & 118,600 & $-$1.351 & 0.0102 & $-$1.800 & $-$0.709 & 0.990 & 0.976 & 0.951 & 0.888 & 0.128 & 0.0939 \\
14.6 & 863 & 86,300 & $-$1.505 & 0.0121 & $-$1.932 & $-$0.855 & 0.992 & 0.982 & 0.963 & 0.914 & 0.118 & 0.0974 \\
14.8 & 501 & 50,100 & $-$1.597 & 0.0181 & $-$2.034 & $-$0.880 & 0.992 & 0.983 & 0.967 & 0.921 & 0.112 & 0.0991 \\
15.0 & 187 & 18,700 & $-$1.459 & 0.0318 & $-$1.978 & $-$0.741 & 0.991 & 0.980 & 0.957 & 0.902 & 0.119 & 0.0968 \\
\hline
\multicolumn{13}{c}{$K_s$} \\
\hline
8.4 & 1,735 & 173,500 & $-$0.007 & $<$0.0001 & $-$0.011 & $-$0.005 & 0.000 & 0.000 & 0.000 & 0.000 & 0.990 & 0.0014 \\
8.6 & 1,735 & 173,500 & $-$0.008 & $<$0.0001 & $-$0.012 & $-$0.006 & 0.000 & 0.000 & 0.000 & 0.000 & 0.980 & 0.0016 \\
8.8 & 1,735 & 173,500 & $-$0.010 & 0.0001 & $-$0.014 & $-$0.007 & 0.000 & 0.000 & 0.000 & 0.000 & 0.980 & 0.0019 \\
9.0 & 1,735 & 173,500 & $-$0.011 & 0.0001 & $-$0.016 & $-$0.008 & 0.000 & 0.000 & 0.000 & 0.000 & 0.971 & 0.0022 \\
9.2 & 1,735 & 173,500 & $-$0.013 & 0.0001 & $-$0.019 & $-$0.009 & 0.000 & 0.000 & 0.000 & 0.000 & 0.962 & 0.0026 \\
9.4 & 1,735 & 173,500 & $-$0.015 & 0.0001 & $-$0.022 & $-$0.010 & 0.001 & 0.000 & 0.000 & 0.000 & 0.952 & 0.0030 \\
9.6 & 1,735 & 173,500 & $-$0.017 & 0.0001 & $-$0.025 & $-$0.011 & 0.003 & 0.000 & 0.000 & 0.000 & 0.943 & 0.0035 \\
9.8 & 1,735 & 173,500 & $-$0.019 & 0.0001 & $-$0.029 & $-$0.013 & 0.007 & 0.000 & 0.000 & 0.000 & 0.926 & 0.0041 \\
10.0 & 1,735 & 173,500 & $-$0.022 & 0.0001 & $-$0.033 & $-$0.015 & 0.017 & 0.000 & 0.000 & 0.000 & 0.917 & 0.0047 \\
10.2 & 1,735 & 173,500 & $-$0.025 & 0.0002 & $-$0.037 & $-$0.017 & 0.039 & 0.000 & 0.000 & 0.000 & 0.893 & 0.0055 \\
10.4 & 1,735 & 173,500 & $-$0.029 & 0.0002 & $-$0.043 & $-$0.019 & 0.079 & 0.001 & 0.000 & 0.000 & 0.877 & 0.0064 \\
10.6 & 1,735 & 173,500 & $-$0.033 & 0.0002 & $-$0.049 & $-$0.022 & 0.143 & 0.002 & 0.000 & 0.000 & 0.855 & 0.0075 \\
10.8 & 1,735 & 173,500 & $-$0.037 & 0.0002 & $-$0.055 & $-$0.025 & 0.231 & 0.006 & 0.000 & 0.000 & 0.826 & 0.0087 \\
11.0 & 1,735 & 173,500 & $-$0.042 & 0.0002 & $-$0.063 & $-$0.028 & 0.342 & 0.017 & 0.000 & 0.000 & 0.800 & 0.0103 \\
11.2 & 1,735 & 173,500 & $-$0.048 & 0.0003 & $-$0.073 & $-$0.031 & 0.461 & 0.038 & 0.001 & 0.000 & 0.769 & 0.0120 \\
11.4 & 1,735 & 173,500 & $-$0.054 & 0.0003 & $-$0.084 & $-$0.034 & 0.578 & 0.079 & 0.002 & 0.000 & 0.730 & 0.0142 \\
11.6 & 1,735 & 173,500 & $-$0.062 & 0.0004 & $-$0.097 & $-$0.038 & 0.677 & 0.141 & 0.005 & 0.001 & 0.690 & 0.0167 \\
11.8 & 1,735 & 173,500 & $-$0.071 & 0.0004 & $-$0.112 & $-$0.042 & 0.757 & 0.229 & 0.014 & 0.001 & 0.649 & 0.0198 \\
12.0 & 1,735 & 173,500 & $-$0.082 & 0.0005 & $-$0.133 & $-$0.048 & 0.820 & 0.340 & 0.039 & 0.003 & 0.606 & 0.0234 \\
12.2 & 1,735 & 173,500 & $-$0.095 & 0.0008 & $-$0.167 & $-$0.053 & 0.863 & 0.465 & 0.101 & 0.010 & 0.562 & 0.0278 \\
12.4 & 1,735 & 173,500 & $-$0.115 & 0.0012 & $-$0.233 & $-$0.061 & 0.897 & 0.591 & 0.207 & 0.039 & 0.515 & 0.0331 \\
12.6 & 1,732 & 173,200 & $-$0.147 & 0.0021 & $-$0.386 & $-$0.072 & 0.925 & 0.707 & 0.351 & 0.110 & 0.461 & 0.0396 \\
12.8 & 1,727 & 172,700 & $-$0.213 & 0.0048 & $-$0.641 & $-$0.092 & 0.951 & 0.813 & 0.525 & 0.224 & 0.394 & 0.0481 \\
13.0 & 1,721 & 172,100 & $-$0.360 & 0.0094 & $-$0.947 & $-$0.129 & 0.972 & 0.897 & 0.705 & 0.383 & 0.309 & 0.0591 \\
13.2 & 1,714 & 171,400 & $-$0.605 & 0.0133 & $-$1.276 & $-$0.211 & 0.986 & 0.952 & 0.851 & 0.580 & 0.228 & 0.0716 \\
13.4 & 1,632 & 163,200 & $-$0.859 & 0.0131 & $-$1.509 & $-$0.381 & 0.994 & 0.981 & 0.937 & 0.766 & 0.177 & 0.0826 \\
13.6 & 1,488 & 148,800 & $-$1.098 & 0.0117 & $-$1.675 & $-$0.630 & 0.997 & 0.993 & 0.977 & 0.897 & 0.147 & 0.0918 \\
13.8 & 1,295 & 129,500 & $-$1.313 & 0.0095 & $-$1.824 & $-$0.893 & 0.999 & 0.997 & 0.992 & 0.962 & 0.128 & 0.0989 \\
14.0 & 1,036 & 103,600 & $-$1.502 & 0.0081 & $-$1.970 & $-$1.130 & 0.999 & 0.998 & 0.996 & 0.987 & 0.115 & 0.1040 \\
14.2 & 705 & 70,500 & $-$1.658 & 0.0071 & $-$2.080 & $-$1.333 & 1.000 & 0.999 & 0.998 & 0.994 & 0.106 & 0.1067 \\
14.4 & 353 & 35,300 & $-$1.799 & 0.0076 & $-$2.170 & $-$1.507 & 1.000 & 1.000 & 0.999 & 0.998 & 0.099 & 0.1084 \\
\hline
\end{longtable}
\par\noindent{\footnotesize For each magnitude bin of each band the table lists the number of images and cells with a value; the median and the 16th and 84th percentiles of the mapped bias over all cells; the fractions of cells below $-0.05$, $-0.10$, $-0.20$, and $-0.50$~mag; and the median completeness. SE is the standard error of the footprint median from 300 bootstrap resamplings of the images (the cells of one image share its PSF model, gain, and $\Delta m_{\rm model}$ constant, so the image is the independent unit). $\sigma_{\rm cell}$ is the median over cells of the per-cell standard error of the median bias (Section~\ref{sec:recovery}), from the cell's recovered stars. The mapped bias is defined in Section~\ref{sec:overview}. Compl. is the median over cells of the completeness, where a cell's completeness is the fraction of its injected synthetic stars that were recovered, that is, the number recovered divided by the number injected (Section~\ref{sec:recovery}).}

\bibliography{references}
\bibliographystyle{aasjournalv7}

\end{document}